\documentclass[12pt]{article}
\pdfoutput=1

\usepackage{geometry,amsmath,amsfonts}
\usepackage{slashed}
\usepackage{epsfig}
\usepackage{latexsym}
\usepackage{graphicx}
\usepackage{amssymb}
\usepackage[caption=false]{subfig}
\usepackage{multirow}
\usepackage{color}
\usepackage{rotating}
\usepackage{ifthen}
\usepackage{cite}
\usepackage{float}

\newcommand{\beq}{\begin{equation}}
\newcommand{\eeq}{\end{equation}}
\newcommand{\bea}{\begin{eqnarray}}
\newcommand{\eea}{\end{eqnarray}}
\newcommand{\gsim}{\lower.7ex\hbox{$\;\stackrel{\textstyle>}{\sim}\;$}}
\newcommand{\lsim}{\lower.7ex\hbox{$\;\stackrel{\textstyle<}{\sim}\;$}}
\newcommand{\nnmb}{\nonumber}

\begin{document}

\vspace*{10mm}

\begin{center}

{\large\bf  A minimal axion-like model for a light pseudoscalar:}

\vspace*{3mm}

\mbox{\large\bf  from the LHC to Yukawa radiation at LEP and FCC-ee}

\vspace*{12mm}

\mbox{ {\sc Giorgio Arcadi}$^{1,2}$ and {\sc Abdelhak~Djouadi}$^{3}$ }

\vspace*{12mm}

{\small
$^1$ Dipartimento di Scienze Matematiche e Informatiche, Scienze Fisiche e Scienze della Terra, \\ Universita degli Studi di Messina, Via Ferdinando Stagno d'Alcontres 31, I-98166 Messina, Italy.\\ \vspace{0.1cm}

$^2$ INFN Sezione di Catania, Via Santa Sofia 64, I-95123 Catania, Italy.\vspace{0.2cm}

$^3$ Departamento de Fisica Te\'orica y del Cosmos,\\ Universidad de Granada, E--18071 Granada, Spain.\\ \vspace{0.2cm}

}

\end{center}

\vspace*{12mm}

\begin{abstract}

We consider a light axion-like pseudoscalar $a$ whose only tree-level couplings are the Yukawa couplings of the CP-odd Higgs boson of a two-Higgs-doublet model (2HDM) in its various flavor configurations, all its interactions with gauge bosons being generated by fermion loops. If all other Higgs states are heavy, this minimal model depends only on the pseudoscalar mass $M_a$ and the parameter $\tan\beta$. Up to an overall mixing factor, it describes the light pseudoscalar state of many extensions of the Standard Model, most notably the NMSSM, but also the 2HD+a model or a 2HDM with a complex singlet. We show that this model, dubbed mALm, is compatible, in a large part of its parameter space, with the electroweak precision data as well as with the constraints from low-energy experiments, flavor physics and the Higgs boson measurements. We summarize the decay and production properties of the light $a$ state and its direct searches  at the LHC. We then study the radiation of the $a$ boson off heavy fermions in $Z$ decays and in $e^+e^-$ collisions, $e^+e^-\!\to\! Z\to\! f\bar f\!+\!a$, proposed long ago by Peter Zerwas and collaborators \cite{Djouadi:1990ms}, which directly probes its Yukawa couplings. We reinterpret old LEP constraints on this process and show that the Tera-$Z$ run of the FCC-ee will probe these couplings down to values of order $10^{-2}$, covering most of the parameter space for masses below a few tens of GeV. These would be the strongest constraints on this minimal axion-like model (mALm). 

\end{abstract}

\newpage

\subsection*{1. Introduction}

Light pseudoscalar bosons, or axion-like particles (ALPs), appear in many extensions of the Standard Model (SM). They are generally the pseudo Nambu--Goldstone bosons of approximate global symmetries that are spontaneously broken at a scale $f_a$, the so-called decay constant, their small mass being protected by the symmetry. The prototype is the QCD axion \cite{Peccei:1977hh,Weinberg:1977ma,Wilczek:1977pj}, introduced to solve the strong CP problem, whose mass and couplings are all inversely proportional to $f_a$, with $m_a\approx m_\pi f_\pi/f_a$ up to a factor of order one. For ALPs, the mass and the couplings are instead independent parameters. They have been extensively studied in an effective field theory (EFT) approach \cite{Georgi:1986df,Bauer:2017nlg,Bauer:2017ris,Bauer:2018uxu,Chala:2020wvs}, in which the ALP couples derivatively to fermions and, independently, to the gauge fields, through operators suppressed by $f_a$ and with a priori arbitrary Wilson coefficients.

The first example of such a state is, however, provided by the two-Higgs-doublet model (2HDM) \cite{Gunion:1989we,Branco:2011iw}. The 2HDM contains two complex doublet fields $\Phi_1$ and $\Phi_2$, with vacuum expectation values $v_1$ and $v_2$ such that $v=(v_1^2+v_2^2)^{1/2}\simeq246$ GeV and $\tan\beta=v_2/v_1$. After electroweak symmetry breaking, the spectrum contains five physical Higgs states: two CP-even $h$ and $H$ bosons, a CP-odd boson that we denote by $a$, and two charged $H^\pm$ bosons. If the scalar potential has an exact global Peccei--Quinn symmetry, the CP-odd state is a massless Goldstone boson: this is the original axion of Weinberg and Wilczek \cite{Weinberg:1977ma,Wilczek:1977pj}. A small explicit breaking of this symmetry by soft terms in the potential makes it massive but light, so that the CP-odd state of a 2HDM is also a pseudo Nambu--Goldstone boson and a light $a$ state is technically natural. Its couplings to fermions depend on $\tan\beta$ and on the way the two doublets couple to up-type quarks, down-type quarks and leptons; four configurations, called Type I, II, X and Y, forbid flavor-changing neutral currents at tree level \cite{Glashow:1976nt,Branco:2011iw}.

In this paper, we consider a minimal and renormalizable realization of a light ALP that we call the minimal axion-like model (mALm): a light pseudoscalar $a$ with the Yukawa couplings of the 2HDM CP-odd boson in the four Type I, II, X and Y configurations, without tree-level couplings to gauge bosons or to the SM-like Higgs boson $h$, and with all its couplings to gauge bosons generated by fermion loops. The model is minimal in the sense that it is the smallest renormalizable field content that gives a light pseudoscalar tree-level couplings to SM fermions, a gauge-singlet state requiring dimension-five operators, and it depends only on two parameters, the mass $M_a$ and $\tan\beta$. It differs from the QCD axion, whose mass and couplings are fixed by $f_a$, and corresponds to the Weinberg--Wilczek axion with its mass freed by an explicit breaking of the Peccei--Quinn symmetry.

All the other new states are assumed to be heavy. The $h$ boson, identified with the Higgs boson observed at the LHC, must then have SM-like couplings: this is the alignment limit $\beta-\alpha=\frac{\pi}{2}$, where $\alpha$ is the mixing angle of the two CP-even states \cite{Carena:2013ooa,Craig:2013hca}. The heavy $H$ and $H^\pm$ states must be nearly degenerate in mass to comply with the electroweak precision data. A crucial quantity is the trilinear coupling $g_{haa}$ of the $h$ boson to two $a$ states: it induces the decays $h\to aa$, which are constrained by the LHC Higgs data, and it must therefore be strongly suppressed. For $M_a<\frac12M_h$, this requires a tuning of the parameters of the scalar potential, and several analyses have shown that a light pseudoscalar is then viable in the 2HDM \cite{Bernon:2014nxa,Broggio:2014mna,Wang:2014sda,Chun:2016hzs,Wang:2025dvj}; a global fit of the aligned 2HDM, in which such a tuning is not enforced, allows for a CP-odd state lighter than the $h$ boson with a mass above about 70 GeV \cite{Coutinho:2024zyp}.

Up to an overall factor $\xi\le1$ multiplying all its couplings, the mALm describes the low-energy limit of several well-motivated extensions of the SM in which a singlet pseudoscalar field is added to the 2HDM. The light state is then a mixture of the doublet and singlet CP-odd fields, and $\xi$ measures its doublet component; as only the latter couples to fermions, all the couplings of the light state are multiplied by $\xi$ (in most cases, our results will be given for $\xi=1$, i.e. for the largest possible couplings). 
This is the case of the 2HD+a model \cite{Ipek:2014gua,Goncalves:2016iyg,Bauer:2017ota,Abe:2018bpo,Arcadi:2022lpp} and, most notably, of the next-to-minimal supersymmetric SM, the NMSSM \cite{Ellwanger:2009dp}, in which the $\mu$ parameter of the minimal supersymmetric extension is generated by the vacuum expectation value of a singlet field.
In the NMSSM, a mostly singlet CP-odd state is naturally very light: it is the pseudo Nambu--Goldstone boson of an approximate $R$ or Peccei--Quinn symmetry of the Higgs potential, which becomes exact when some of its trilinear couplings vanish \cite{Dobrescu:2000jt}.
It couples to fermions as a Type II pseudoscalar, again up to the mixing  $\xi$. 

We perform a comprehensive study of the mALm. We show that the model is compatible with the electroweak precision data provided the heavy $H$ and $H^\pm$ states are nearly degenerate in mass, and we summarize the low-energy, flavor and LHC constraints. The low-energy constraints come from the radiative $\gamma a$ decays of the $\Upsilon$ resonances, from $B$-meson physics and from the anomalous magnetic moment of the muon, $(g-2)_\mu$. At the LHC, the $a$ boson is mainly produced in gluon fusion through heavy quark loops and, at large $\tan\beta$ in some configurations, in $b\bar b$ fusion, and it is searched for in its decays into muon pairs, $a\to\mu^+\mu^-$ \cite{Boos:2003jt,CMS:2019mmu,CMS:2019buh,LHCb:2020ysn}; it can also be produced in the decays $h\to aa$. These constraints exclude some parts of the parameter space, but large regions remain allowed. We give the $a$ decay branching ratios in the four configurations, including the loop-induced decays into massive gauge bosons, which are shown to be irrelevant in practice, and the production cross sections at the LHC.
We also find that the decay $Z\to a\gamma$, the standard probe of ALPs with couplings to electroweak gauge bosons, is extremely suppressed in our model.

The main part of the paper is devoted to the radiation of the light pseudoscalar off heavy fermions in $e^+e^-$ collisions, $e^+e^-\to f\bar fa$. This process was proposed long ago for $Z$ boson decays at LEP by Peter Zerwas and collaborators \cite{Djouadi:1990ms} and, independently, by Kalinowski and Nilles \cite{Kalinowski:1990ba},\footnote{These two papers, which appeared at about the same time, were at the origin of the collaboration between Jan Kalinowski, Peter Zerwas and one of us (A.D.), which led to Refs.~\cite{Djouadi:1991tk,Djouadi:1992mpla} and to many other papers on Higgs physics in the following decade.} and it was extended to higher energies \cite{Djouadi:1991tk,Djouadi:1992mpla,Kalinowski:1996yuk,Djouadi:2005gi}. As it directly probes the Yukawa couplings of the $a$ boson, independently of the loop-induced interactions and of the scalar potential, it is the most model-independent probe of a light pseudoscalar. We reinterpret the LEP constraints and show that, with the $5\times 10^{12}$ $Z$ bosons expected at the Tera-$Z$ run of the FCC-ee \cite{FCC:2018evy,FCC:2025lpp}, the bottom and $\tau$ Yukawa couplings of the light $a$ boson will be probed down to values of order $10^{-2}$. This covers most of the $[M_a,\tan\beta]$ plane for masses below a few tens of GeV in all four configurations, well beyond the present constraints.

The paper is organized as follows. In section 2, we define the model and discuss the theoretical and experimental constraints on it. In section 3, we summarize the decays of the $a$ boson and its production at the LHC, including the loop-induced decays $h\to aa$ and $h\to Za$. Section 4 is devoted to the Yukawa radiation process in $Z$ decays at LEP and at the FCC-ee, and in $e^+e^-$ collisions at higher energies, and section 5 contains our conclusions. In the Appendix, we discuss the various realizations of the mALm, namely the 2HDM, the 2HD+a model, the 2HDM with a complex singlet and the NMSSM, and their viability.

\subsection*{2. The model and its constraints}

Our starting point is the 2HDM with two doublet fields $\Phi_1$ and $\Phi_2$ and a CP-conserving scalar potential with a softly broken $Z_2$ symmetry \cite{Gunion:1989we,Branco:2011iw},
\bea
V &=& m_{11}^2\Phi_1^\dagger\Phi_1+m_{22}^2\Phi_2^\dagger\Phi_2-m_{12}^2\big(\Phi_1^\dagger\Phi_2+{\rm h.c.}\big)+\frac{\lambda_1}{2}(\Phi_1^\dagger\Phi_1)^2 \nnmb \\
&& +\frac{\lambda_2}{2}(\Phi_2^\dagger\Phi_2)^2+\lambda_3(\Phi_1^\dagger\Phi_1)(\Phi_2^\dagger\Phi_2)+\lambda_4(\Phi_1^\dagger\Phi_2)(\Phi_2^\dagger\Phi_1)+\frac{\lambda_5}{2}\Big[(\Phi_1^\dagger\Phi_2)^2+{\rm h.c.}\Big] ,
\label{eq:V}
\eea
where the two fields acquire the vacuum expectation values $v_1$ and $v_2$ with $\tan\beta=v_2/v_1$ and $v=(v_1^2+v_2^2)^{1/2}\simeq246$ GeV. Introducing the mass parameter $M^2=m_{12}^2/(\sin\beta\cos\beta)$, the quartic couplings are related to the masses of the CP-even $h,H$, the CP-odd and the charged Higgs states in the alignment limit $\beta-\alpha=\frac{\pi}{2}$, in which $h$ is SM-like, by \cite{Branco:2011iw}
\bea
&& \lambda_1v^2=M_h^2+(M_H^2-M^2)\tan^2\beta , \ \ \lambda_2v^2=M_h^2+(M_H^2-M^2)\cot^2\beta , \nnmb \\
&& \lambda_3v^2=M_h^2-M_H^2+2M_{H^\pm}^2-M^2 , \ \ \lambda_4v^2=M_a^2+M^2-2M_{H^\pm}^2 , \ \ \lambda_5v^2=M^2-M_a^2 ,
\label{eq:lambdas}
\eea
where we denote the CP-odd state by $a$. Its mass $M_a^2=M^2-\lambda_5v^2$ vanishes when $m_{12}^2$ and $\lambda_5$, which break a global $U(1)$ symmetry of the potential, vanish, so that a light $a$ state is technically natural. The mALm retains only the $a$ state and its Yukawa interactions\footnote{The derivative coupling of an ALP to fermions, $\frac{c_{ff}}{2\Lambda}\,\partial^\mu a\, \bar f\gamma_\mu\gamma_5 f$, is equivalent, after use of the equations of motion, to the pseudoscalar Yukawa coupling $-c_{ff}\frac{m_f}{\Lambda}\, a\, \bar f i\gamma_5 f$ up to anomalous couplings to gauge bosons \cite{Bauer:2017ris}. With the identification $c_{ff}/\Lambda=g_{aff}/v$, this is precisely the coupling that we adopt; the mALm thus corresponds to an ALP whose couplings to gauge bosons vanish at tree level in this Yukawa basis and are entirely generated, and predicted, by the fermion loops.}
\beq
-{\cal L}_{\rm Yuk} = -i \sum_f \frac{m_f}{v} \, g_{aff} \, \bar f \gamma_5 f a \, ,
\label{eq:Lyuk}
\eeq
with the reduced couplings $g_{aff}$ in terms of $\tan\beta$ given in Table~\ref{table:cplgs} \cite{Branco:2011iw}. Here, we will allow for a generous variation of this parameter, $10^{-1} \leq \tan\beta \leq 10^{2}$, although the extreme values might endanger perturbation theory. We assume that the $H$ and $H^\pm$ states are heavy. In extensions with an additional singlet, the light state is an admixture of the doublet and singlet CP-odd fields and all its couplings to fermions, and hence the loop-induced couplings to gauge bosons, are multiplied by a common factor $\xi\le1$: the branching ratios of the $a$ boson are independent of $\xi$ and all production rates scale like $\xi^2$. Our results are given for $\xi=1$ and are obtained for $\xi<1$ by the replacement $g_{aff}\to\xi\, g_{aff}$, except for the $haa$ and $hZa$ couplings discussed below. 

In the alignment limit, the couplings of the CP-odd state to a $Z$ boson and a CP-even Higgs boson, using $s_W^2= 1-c_W^2 \equiv \sin^2\theta_W$,  read
\bea
g_{hZa}&=&\frac{g}{2c_W}\cos(\beta-\alpha)\,(p_h+p_a)^\mu\to0 , \nnmb \\
g_{HZa}&=&\frac{g}{2c_W}\sin(\beta-\alpha)\,(p_H+p_a)^\mu\to\frac{g}{2c_W}(p_H+p_a)^\mu ,
\label{eq:ghZa}
\eea
so that the decay $h\to Za$ is absent at tree level, while $a\to ZH$ is kinematically closed. This is not the case of the $haa$ coupling: writing ${\cal L}\ni-\frac12 g_{haa}\,haa$, one has in the alignment limit
\beq
g_{haa}=\frac{1}{v}\left(M_h^2+2M_a^2-2M^2\right) ,
\label{eq:ghaa}
\eeq
leading to the partial decay width
\beq
\Gamma(h\to aa)=\frac{g_{haa}^2}{32\pi M_h}\,\beta_a , \ \ \ \beta_a=\sqrt{1-4M_a^2/M_h^2} .
\label{eq:Ghaa}
\eeq
For heavy $H$ and $H^\pm$ states with $M\approx M_H$, this leads to a huge $h\to aa$ rate. The coupling vanishes only if $M^2=M_a^2+\frac12M_h^2\approx(90~{\rm GeV})^2$, which requires a tuning of $m_{12}^2$ at the percent level to satisfy BR$(h\to aa)<0.11$ \cite{Arcadi:2021zdk}. With this value of $M$, the quartic couplings of eq.~(\ref{eq:lambdas}) grow like $(M_H^2-M^2)\tan^2\beta/v^2$ and perturbative unitarity limits the common mass $M_H=M_{H^\pm}$ to about 700, 360, 250, 165 and 115 GeV for $\tan\beta=1$, 2, 3, 5 and 10, respectively.\footnote{We use the criterion $|{\rm Re}a_0|<\frac12$ for the eigenvalues of the tree-level scattering matrix. With the looser condition $|a_0|<1$, these limits become about $1000, 510, 345, 220$ and 135 GeV for $\tan\beta=1$, 2, 3, 5 and 10, and the limit $M_H\lsim550$ GeV obtained below for $M\approx M_H$ becomes $M_H\lsim780$ GeV; in the Type II and Y configurations, the window above the $B\to X_s\gamma$ bound then extends to $\tan\beta\approx1.5$ and $M_{H^\pm}\approx1$ TeV. Close to these limits, however, the quartic couplings are of order ten and perturbation theory becomes unreliable.} In a pure 2HDM, a light $a$ boson with heavy $H,H^\pm$ states and no $h\to aa$ decays is thus possible only for $\tan\beta\approx1$; in particular, it is compatible with the bound $M_{H^\pm}\gsim580$ GeV in the Type II and Y configurations only in the narrow range $M_{H^\pm}\approx 580$--700 GeV. In the 2HD+a model and in the NMSSM, the additional parameters of the scalar potential allow to obtain $g_{haa}\approx0$ for heavy states \cite{Arcadi:2021zdk} when the light state has a sizeable singlet component, $\xi<1$, as discussed in the Appendix, and we will assume in the following that the tree-level $haa$ coupling vanishes, so that the $h\to aa$ and $h\to Za$ decays are generated only at the quantum level, as discussed in section 3.

\begin{table}[H]
\renewcommand{\arraystretch}{1.2}
\begin{center}
\begin{tabular}{|c|c|c|c|c|}
\hline
~~~~~~ &  Type I & Type II & Type X & Type Y \\ \hline
$g_{att}$ & $\cot\beta$ & $\cot\beta$ & $\cot\beta$ & $\cot\beta$ \\ \hline
$g_{abb}$ & $-\cot\beta$ & ${\tan\beta}$ & $-\cot\beta$ & ${\tan\beta}$ \\ \hline
$g_{a\tau\tau}$ & $-\cot\beta$ & ${\tan\beta}$ & ${\tan\beta}$ & $-\cot\beta$ \\ \hline
\end{tabular}
\vspace*{1mm}
\caption{Reduced couplings of the $a$ boson to third generation fermions in the four 2HDM configurations; the couplings to the first two generations follow those of the third one.}
\label{table:cplgs}
\end{center}
\vspace*{-8mm}
\end{table}

The couplings of the $a$ boson to gauge bosons are generated by fermion triangle loops. The decay widths into gluons and photons read \cite{Djouadi:2005gj,Spira:1995rr}
\bea
\Gamma(a\to gg) &=& \frac{G_F\alpha_s^2M_a^3}{36\sqrt2\pi^3}\Big|\frac34\sum_q g_{aqq}A^a_{1/2}(\tau_q)\Big|^2\left[1+E_a\frac{\alpha_s}{\pi}\right] , \ \ E_a=\frac{97}{4}-\frac{7}{6}N_F , \nnmb \\
\Gamma(a\to\gamma\gamma) &=& \frac{G_F\alpha^2M_a^3}{128\sqrt2\pi^3}\Big|\sum_f N_cQ_f^2\,g_{aff}A^a_{1/2}(\tau_f)\Big|^2 ,
\label{eq:ggaa}
\eea
where the NLO QCD factor for $a\!\to\! gg$ is given in the limit $m_t\gg M_a$ and the QCD correction to the top loop in $a\!\to\gamma\gamma\!$ vanishes in this limit. With $\tau_f=M_a^2/4m_f^2$, the  form factor is
\bea
A^a_{1/2}(\tau)=2\tau^{-1}f(\tau) , \ \ \ f(\tau)=\left\{\begin{array}{ll}\arcsin^2\sqrt\tau & \tau\le1 \\ -\frac14\left[\log\frac{1+\sqrt{1-\tau^{-1}}}{1-\sqrt{1-\tau^{-1}}}-i\pi\right]^2 & \tau>1\end{array}\right. ,
\label{eq:FF}
\eea
and approaches $A^a_{1/2}\to 2$ for a heavy fermion, which does not decouple, while it is suppressed by $m_f^2/M_a^2$ up to logarithms for a light fermion; the $t$ and $b$  loops thus interfere destructively in the Type II and Y configurations and constructively in the Type I and X ones.

The partial widths for the decays into fermion pairs, which dominate in general, read
\beq
\Gamma(a\to f\bar f)=\frac{N_cG_Fm_f^2M_a}{4\sqrt2\pi}\,g_{aff}^2\,\beta_f\,\Delta_f , \ \ \ \beta_f=\sqrt{1-4m_f^2/M_a^2} ,
\label{eq:aff}
\eeq
where only one power of the velocity appears as the pair is produced in an S-wave. For quarks, we use the running mass $\bar m_q(M_a)$ and the QCD factor, as implemented in HDECAY \cite{Djouadi:1997yw,Djouadi:2018xqq},
\bea
\Delta_q &=& 1+5.67\bar\alpha_s+(35.94-1.36N_F)\bar\alpha_s^2+(164.14-25.77N_F+0.259N_F^2)\bar\alpha_s^3 \nnmb \\
&& +\bar\alpha_s^2\left[\frac{23}{6}-\log\frac{M_a^2}{m_t^2}+\frac16\log^2\frac{\bar m_q^2}{M_a^2}\right]\frac{g_{att}}{g_{aqq}} , \ \ \ \bar\alpha_s=\frac{\alpha_s(M_a)}{\pi} ,
\label{eq:Dq}
\eea
where the last term is the top-quark induced contribution specific to the pseudoscalar \cite{Chetyrkin:1998mw}; for the top quark, the full ${\cal O}(\alpha_s)$ correction of Refs.~\cite{Drees:1990dq,Djouadi:1995gt} is used. In the limit $M_a\ll m_t$, the top quark loop corresponds to the effective ALP coupling $C_{\gamma\gamma}/\Lambda\simeq 3.4\times 10^{-2}\cot\beta$ TeV$^{-1}$ in the normalization of Ref.~\cite{Bauer:2017ris}. The decays $a\to Z\gamma$, $ZZ$ and $W^+W^-$ are also generated by fermion loops in which, for $W/Z$, both vector and axial-vector couplings enter \cite{Bernreuther:2009avvx}. 
 
Let us now discuss the precision and low-energy constraints on the model. 
A light $a$ is compatible with electroweak precision data provided the heavy $H$ and $H^\pm$ states are nearly degenerate in mass. In the alignment limit, the contribution to the $T$ parameter reads \cite{Branco:2011iw}
\beq
\Delta T = \frac{F(M_{H^\pm}^2,M_a^2)+F(M_{H^\pm}^2,M_H^2)-F(M_a^2,M_H^2)}{16\pi s_W^2 M_W^2} , \ \
F(x,y)=\frac{x+y}{2}-\frac{xy}{x-y}\log\frac{x}{y} ,
\label{eq:T}
\eeq
with $F(x,x)\!=\!0$. It vanishes not only when all states are degenerate but also when $M_{H^\pm}=M_H$, independently of $M_a$, a consequence of a twisted custodial symmetry. Requiring $|\Delta T|<0.12$ \cite{ParticleDataGroup:2020ssz}, the splitting $|M_{H^\pm}\!-\!M_H|$ should not exceed about 30, 15 and 11 GeV for $M_H=300$, 600 and 800 GeV, respectively, for a light $a$ boson. The contribution to the $S$ parameter in the alignment limit
and for $M_a \! \ll\! M_Z\! \ll \! M_H \! =\!M_{H^\pm}$,  approaches the value $\Delta S\to -\frac{5}{72\pi} \! \simeq \! -0.022$, independently of the masses, which is well within the experimental bounds. 

For $M\approx M_H$, the hierarchy $M_a\ll M_H\approx M_{H^\pm}$ implies, however, large quartic couplings $\lambda_5\approx-\lambda_4\approx M_H^2/v^2$, and perturbative unitarity limits the heavy masses to $M_H\lsim 550$ GeV. In the Type II and Y configurations, this is below the bound $M_{H^\pm}\gsim 580$ GeV from $B\to X_s\gamma$ \cite{Misiak:2017bgg}, while in the Type I and X cases the heavy states can be much lighter; these constraints are relaxed in the extensions with a singlet, in which the quartic couplings involve the mass of the doublet component rather than $M_a$, see the Appendix.

Low-energy and pre-LHC data constrain the light state through its Yukawa couplings, the gauge couplings being loop suppressed. The decay $Z\to a\gamma$, the standard probe of ALPs coupled to electroweak gauge bosons \cite{Bauer:2017ris,Bauer:2018uxu}, is mediated here by fermion loops in which only the vector $Z$ coupling $v_f=\frac12I_f^3-Q_fs_W^2$ enters,
\begin{eqnarray}
\Gamma(Z\to a\gamma)=\frac{\alpha^2M_Z^3}{96\pi^3s_W^2c_W^2v^2}\left(1-\frac{M_a^2}{M_Z^2}\right)^3\Big|\sum_fN_cQ_fv_f\,g_{aff}\,2I_2(\tau_f^{-1},\lambda_f)\Big|^2 , \nonumber \\
\label{eq:Zgam}
I_2(x,y)=-\frac{xy}{2(x-y)}\big[f(x^{-1})-f(y^{-1})\big] , \ \ \ \tau_f=\frac{M_a^2}{4m_f^2} , \ \ \lambda_f=\frac{4m_f^2}{M_Z^2} ,
\end{eqnarray} 
normalized such that $2I_2\to1$ for a heavy fermion \cite{Djouadi:2005gj}. We find BR$(Z\to a\gamma)\lsim 2.5\times10^{-8}\cot^2\beta$ in Type I and at most $7\times10^{-7}$ in the Type II and Y configurations with $\tan\beta=50$, far below the LEP sensitivity; since BR$(a\to\gamma\gamma)$ is also tiny, the three-photon searches that constrain ALPs do not apply. For $M_a<M_\Upsilon$, the radiative decays $\Upsilon\to\gamma a$ have rates BR$(\Upsilon(1S)\to\gamma a)\approx 10^{-4}g_{abb}^2$ \cite{Wilczek:1977zn}, up to sizable QCD and relativistic corrections~\cite{Nason:1986tr}, and the CLEO, BaBar and Belle limits \cite{CLEO:2008ead,BaBar:2009mumu,BaBar:2009tautau,BaBar:2012tau1S,Belle:2021rcl,Domingo:2010am} exclude $\tan\beta\gsim1$ in the Type II and Y configurations for $M_a\lsim 9$ GeV, and $\tan\beta\lsim 2$--10 in the Type I and X cases. 

The Type X model at large $\tan\beta$ was the standard 2HDM explanation of the muon $(g-2)$ anomaly \cite{Abe:2015oca,Chun:2016hzs,Jueid:2021avn,Arcadi:2022dmt}, which is also constrained by lepton universality in $Z$ and $\tau$ decays; with the final Fermilab measurement \cite{Muong2:2025final} now in agreement with the SM prediction \cite{Aliberti:2025wp}, $(g-2)_\mu$ becomes a constraint on this scenario. For $M_a\lsim5$ GeV, the decays $B\to Ka$ and $K\to\pi a$ are generated by top quark and $W$ boson loops ($\propto\cot\beta$) as well as charged Higgs loops \cite{Dolan:2014ska}, while $B_s\to\mu^+\mu^-$ receives $a$ exchange contributions enhanced in the Type II and X configurations at large $\tan\beta$. These constraints depend on $M_{H^\pm}$ and mostly affect the region of small $\tan\beta$ for $M_a\lsim5$ GeV, where the top quark loops are enhanced. 

The most severe flavor constraint is, however, the one from the inclusive decay $B\to X_s\gamma$, which does not involve the light $a$ but the $H^\pm$ boson. In the Type II and Y configurations, it requires $M_{H^\pm}\gsim580$ GeV for any value of $\tan\beta$ \cite{Misiak:2017bgg}, while in the Type I and X, where the $H^\pm$ couplings to quarks are suppressed by $\cot\beta$, it only excludes  $\tan\beta\lsim1$--2 for $M_{H^\pm}$ of a few hundred GeV. As discussed above and in the Appendix, this is the killer constraint for the pure 2HDM realization of the mALm in the Type II and Y configurations, while it is evaded in the extensions with a singlet, in which the $H^\pm$ state can be much heavier.

Finally, the decay $h\to aa$, generated at the loop level, constrains the region of small $\tan\beta$ through the Higgs signal strengths and the dedicated LHC searches \cite{ATLAS:2020kdi,Haisch:2018kqx}, as will be discussed in section 3. At the LHC, an important constraint comes from the search for neutral Higgs bosons decaying into muon pairs, a channel proposed for the MSSM in the intense-coupling regime \cite{Boos:2003jt} and searched for by CMS for masses between 130 and 1000 GeV \cite{CMS:2019mmu}. We have evaluated $\sigma(pp\to a)\times{\rm BR}(a\to\mu^+\mu^-)$ in the four configurations and compared it to the CMS limit, normalized to the excluded value $\tan\beta\approx10$--60 for $M_a=130$--600 GeV in the MSSM, where the $H$ and $A$ states contribute equally. For $M_a=130$--300 GeV, this excludes $\tan\beta\gsim14$--40 in the Type II configuration, where both the $b\bar b\to a$ rate and the $a\to\mu^+\mu^-$ coupling are enhanced, but only small values $\tan\beta\lsim0.4$--0.8 in the Type I and Y configurations, where the production rate scales like $\cot^2\beta$ while BR$(a\to\mu^+\mu^-)$ is independent of $\tan\beta$ or suppressed; in Type X, only a narrow range $\tan\beta\approx1.4$--2.7 is excluded at $M_a=130$ GeV. Above $M_a\approx 400$ GeV, there is no constraint. 

For lighter states, the most severe constraints come from the searches for narrow dimuon resonances below 200 GeV by CMS \cite{CMS:2019buh} and for low-mass dimuon resonances by LHCb \cite{LHCb:2020ysn}, which have been recast for light pseudoscalars in Refs.~\cite{Haisch:2018kqx,Argyropoulos:2022ezr} and in the 2HD+a model in Ref.~\cite{Arcadi:2022lpp}. To apply them to the mALm, we have extracted the limit on $\sigma(pp\to a)\times{\rm BR}(a\to\mu^+\mu^-)$ in the range $M_a=11$--75 GeV from the Type I exclusion of Ref.~\cite{Arcadi:2022lpp} with a mixing factor $\sin\theta=0.7$; with this limit, which is of the order of 35 fb at 11 GeV and 3 fb above 50 GeV, our cross sections and branching ratios reproduce the exclusions of Ref.~\cite{Arcadi:2022lpp} in the Type II and X configurations. For the mALm, which corresponds to $\sin\theta=1$, the constraint excludes $\tan\beta\lsim4$--6 in Type I, $\tan\beta\lsim2$--3 in Type Y and $0.2\lsim\tan\beta\lsim15$--22 in Type X, while in the Type II configuration, where both the production rate and the $a\to\mu^+\mu^-$ decay are enhanced at large $\tan\beta$, the entire range $0.1\le\tan\beta\le100$ is excluded for $11\lsim M_a\lsim75$ GeV. The Yukawa radiation process at LEP, which gives the only pre-LHC constraint for masses above 10 GeV, is discussed in section 4.\vspace{-2mm}

\subsection*{3. Production of the light $\mathbf{a}$ boson at the LHC}

\begin{figure}[!h]
\vspace*{-3mm}
\centering
\includegraphics[width=0.49\linewidth]{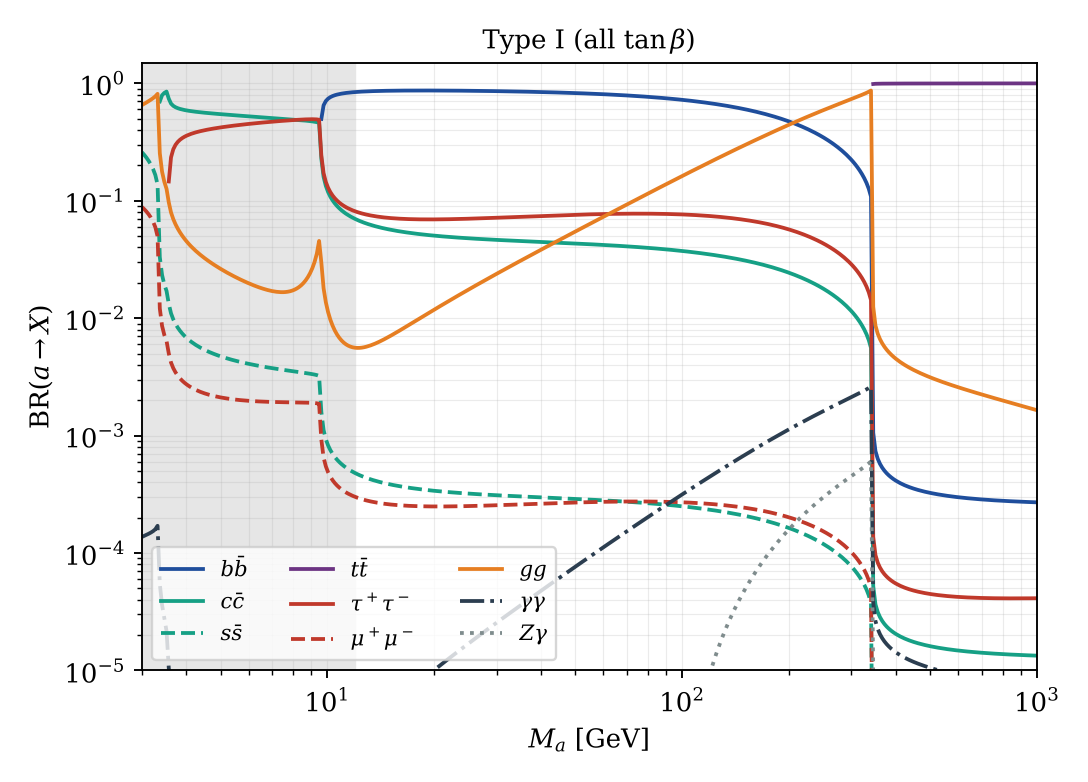}~\includegraphics[width=0.49\linewidth]{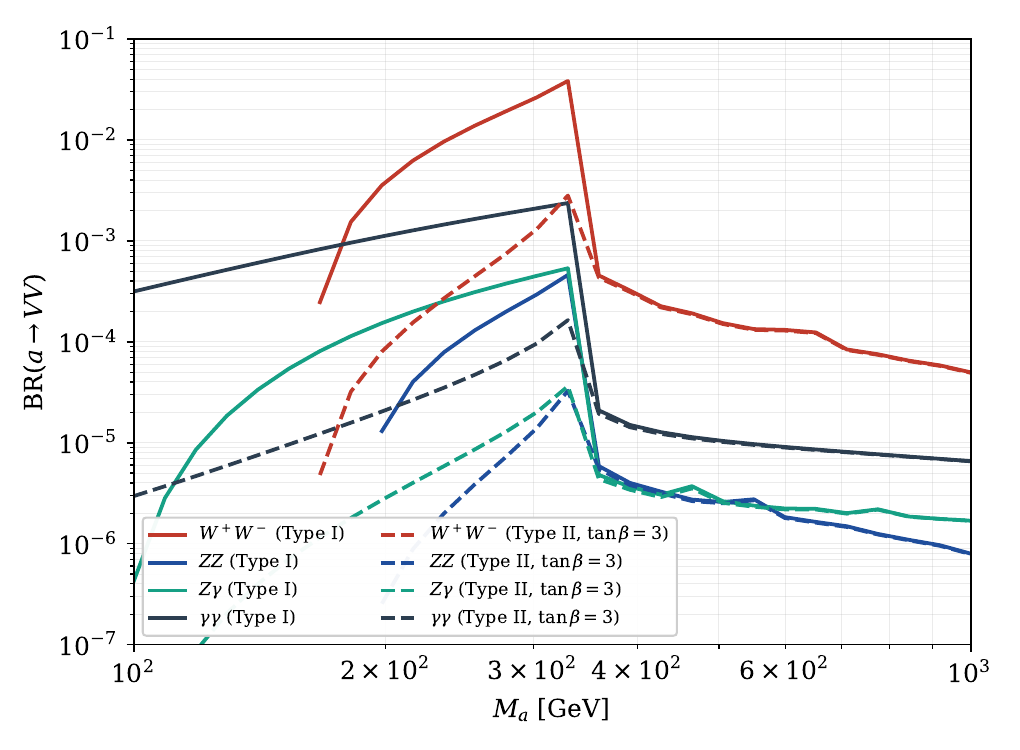}
\vspace*{-3mm}
\caption{Left: the $a$ branching ratios in the Type I configuration, independent of $\tan\beta$; the region below 12 GeV is shaded. Right: branching ratios for the loop-induced decays into $WW,ZZ, Z\gamma,\gamma\gamma$ in the Type I (solid) and Type II with $\tan\beta=3$ (dashed) configurations.}
\label{fig:BR}
\vspace*{-3mm}
\end{figure}

The $a$ boson decays mostly into the heaviest kinematically accessible fermions, with the partial widths of eq.~(\ref{eq:aff}). In the Type I configuration, all couplings scale as $\cot\beta$ and the branching ratios, shown in the left panel of Fig.~\ref{fig:BR}, are independent of $\tan\beta$: below the $t\bar t$ threshold, $a\to b\bar b$ dominates with $\tau^+\tau^-$ and $c\bar c$ at the level of 5\%, while the loop-induced $a\to gg$ decay grows like $M_a^3$ and becomes dominant between 200 GeV and $2m_t$. In the Type II and Y cases with $\tan\beta\gsim3$, one has BR$(a\to b\bar b)\approx 90$\% and 98\% respectively, while in the Type X case BR$(a\to\tau^+\tau^-)\approx 99.5$\% and BR$(a\to\mu^+\mu^-)\approx0.35$\%. The state decays promptly in most of the parameter space. For $M_a\lsim 12$ GeV, the hadronic decays cannot be described in the partonic picture and the mixing with the $\eta_c$ and $\eta_b$ states should be included \cite{Drees:1990dq,Domingo:2011rn,Haisch:2018kqx}.

The loop-induced decays into electroweak gauge bosons are shown in the right panel of Fig.~\ref{fig:BR}. They are very small: BR$(a\to\gamma\gamma)$ does not exceed $3\times10^{-3}$ and BR$(a\to ZZ,Z\gamma)$ stay below $5\times 10^{-4}$, while BR$(a\to W^+W^-)$ reaches the percent level only in the Type I configuration in the narrow window between the $WW$ and $t\bar t$ thresholds, in agreement with Ref.~\cite{Bernreuther:2009avvx}. These decays are thus irrelevant in practice.

\begin{figure}[!h]
\centering
\includegraphics[width=1\linewidth]{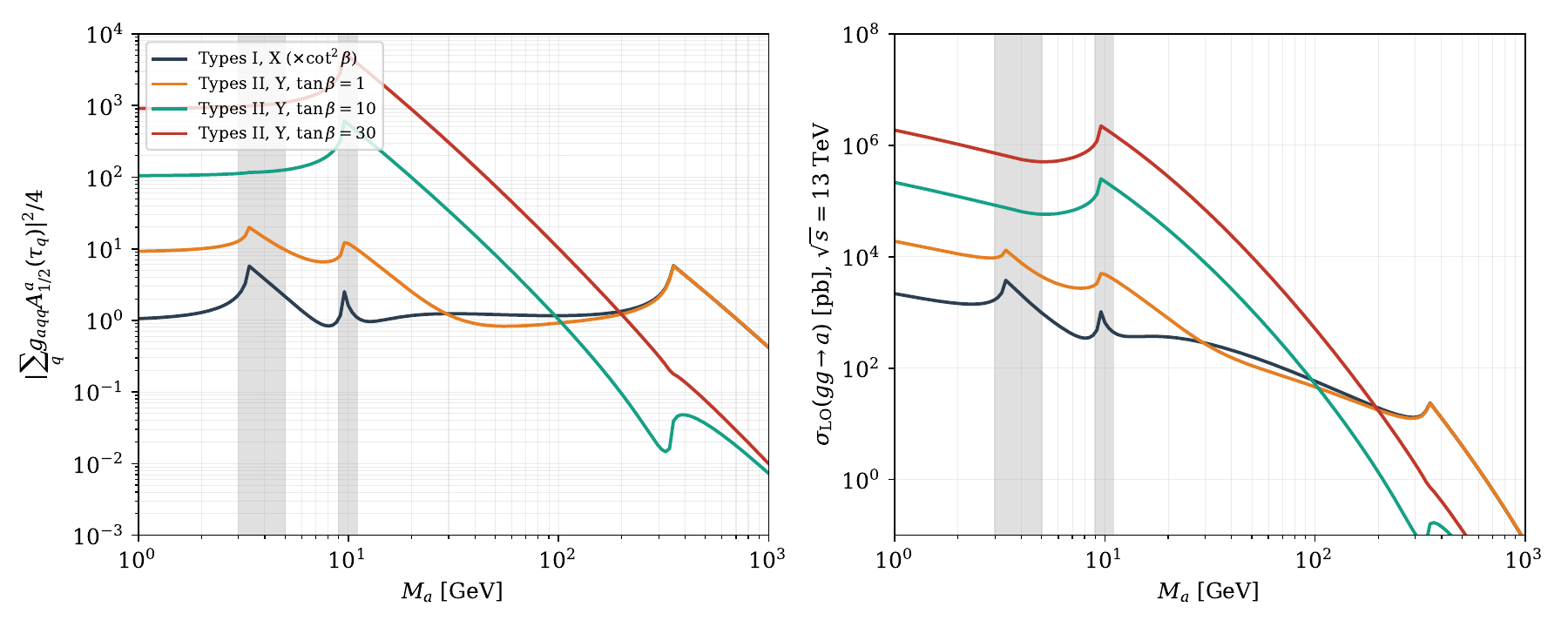}
\vspace*{-8mm}
\caption{Squared quark loop amplitude for $gg\to a$ normalized to a heavy top quark with $g_{att}=1$ (left) and leading order cross section $\sigma(gg\to a)$ at $\sqrt s=13$ TeV (right), for the Type I and X configurations (to be multiplied by $\cot^2\beta$) and the Type II and Y configurations with $\tan\beta=1$, 10 and 30. The shaded bands indicate the quarkonium mixing regions.}
\label{fig:gg}
\vspace*{-1mm}
\end{figure}

At the LHC, the main production process is gluon fusion through heavy quark loops \cite{Spira:1995rr}. Its leading order cross section at $\sqrt s=13$ TeV is shown in Fig.~\ref{fig:gg} starting at $M_a=1$ GeV, together with the squared amplitude, with the scale set to $\max(M_a/2, 2~{\rm GeV})$. For masses well below $2m_c$, the charm and bottom quarks behave as heavy quarks and do not decouple from the amplitude, which becomes proportional to $\sum_q g_{aqq}$; this leads to a factor of nine enhancement of the rate in the Type II and Y configurations with $\tan\beta=1$ compared to Type I and X, where the bottom and top contributions cancel. The amplitude also exhibits peaks at the $c\bar c$ and $b\bar b$ thresholds, where $|A^a_{1/2}|=\pi^2/2$, which are artefacts of the free quark description: as shown in Ref.~\cite{Haisch:2018kqx}, the mass ranges 3--5 GeV and 9--11 GeV require a treatment of quarkonium mixing and threshold effects. Including the higher order QCD corrections \cite{Spira:1995rr,Ahmed:2016otz}, one obtains for instance $\sigma(gg\to a)\approx 610\cot^2\beta$ pb at $M_a=52$ GeV in the Type I and X configurations. 

\begin{figure}[!h]
\centering
\includegraphics[width=0.5\linewidth]{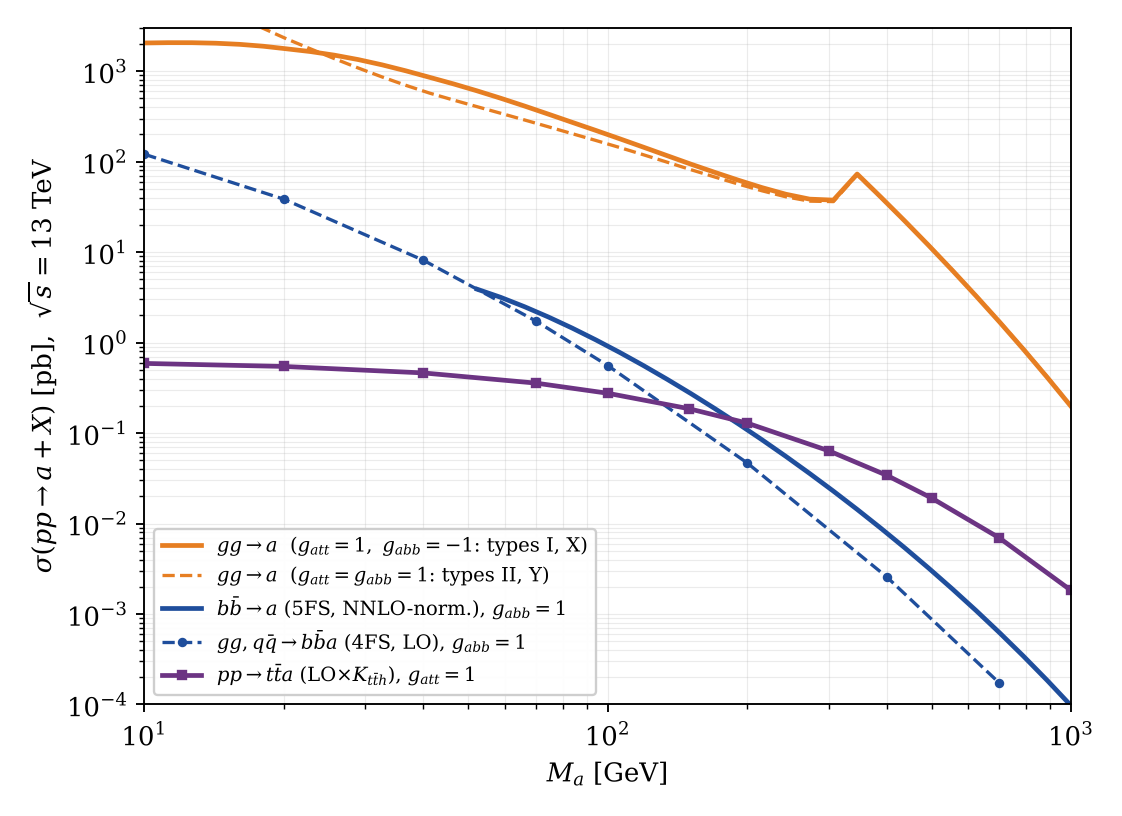}~\includegraphics[width=0.5\linewidth]{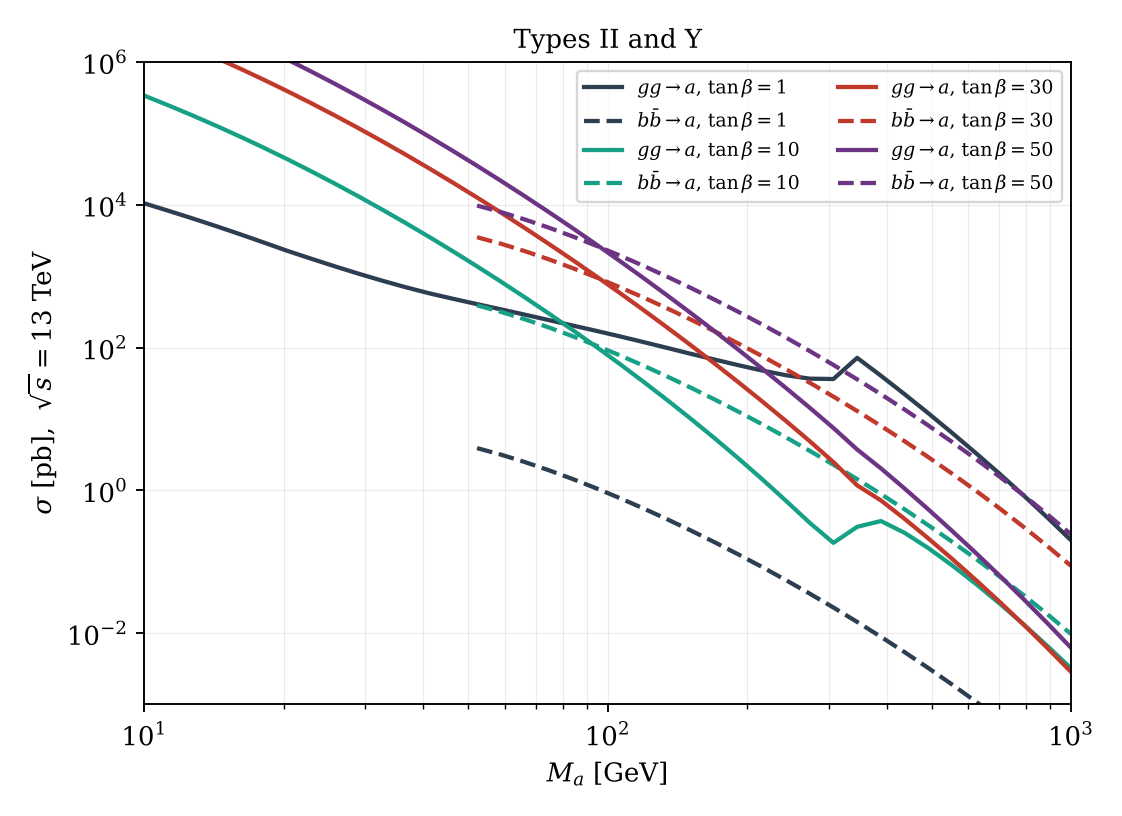}
\vspace*{-8mm}
\caption{Left: $a$ production cross sections at $\sqrt s=13$ TeV for unit reduced couplings in $gg\to a$, $b\bar b\to a$, $gg,q\bar q\to b\bar ba$ and $pp\to t\bar ta$. Right: $gg\to a$ and $b\bar b\to a$ in the Type II and Y configurations for several $\tan\beta$ values.}
\label{fig:xs}
\vspace*{-2mm}
\end{figure}

In the Type II and Y cases at large $\tan\beta$, the bottom quark loop and $b\bar b\to a$ fusion dominate, with rates exceeding the $\mu$b level at $M_a\lsim10$ GeV for $\tan\beta=30$. The associated production $pp\to t\bar ta$, which probes $g_{att}=\cot\beta$ in all configurations, saturates at about $0.6\cot^2\beta$ pb for a light state. These signals are constrained by the CMS and LHCb searches for light dimuon resonances \cite{CMS:2019buh,LHCb:2020ysn}, as recast in Refs.~\cite{Haisch:2018kqx,Argyropoulos:2022ezr}. The cross sections including higher order QCD corrections \cite{Spira:1995rr,Ahmed:2016otz,LHCHiggsCrossSectionWorkingGroup:2016ypw} for $gg\to a$, $b\bar b\to a$, $gg,q\bar q\to b\bar ba$ and $pp\to t\bar ta$, the last two computed with MadGraph5\_aMC@NLO \cite{Alwall:2014hca}, are summarized in Fig.~\ref{fig:xs} for masses above 10 GeV.

Light $a$ bosons can also be produced in the decays of the SM-like Higgs boson, $h\to aa$ and $h\to Za$, which are generated at one loop when the tree-level couplings vanish. The fermion triangle diagrams give for the $haa$ coupling, in the $\overline{\rm MS}$ scheme,
\beq
g_{haa}^{\rm 1-loop}=\sum_f\frac{N_c\,m_f^4\,g_{aff}^2}{4\pi^2v^3}\left[2B_0(M_h^2;m_f,m_f)+(M_h^2-2M_a^2)\,C_0(M_a^2,M_a^2,M_h^2;m_f,m_f,m_f)\right],
\label{eq:ghaaloop}
\eeq
to be inserted in eq.~(\ref{eq:Ghaa}), where $B_0$ and $C_0$ are the Passarino--Veltman two- and three-point functions \cite{Passarino:1978jh}, given for instance in Ref.~\cite{Denner:1991kt}. The top-quark contribution was given in Ref.~\cite{Arcadi:2021zdk}, based on the complete one-loop calculation of the $h\to AA$ decay in the MSSM of Ref.~\cite{Heinemeyer:1996tg}; our result is twice the expression quoted in Ref.~\cite{Arcadi:2021zdk}, the factor of two accounting for the two orientations of the fermion loop. The divergent part of $B_0$ renormalizes the quartic couplings, so that the result depends on the renormalization scale $\mu$. 

The top quark dominates for $\tan\beta\lsim10$ and gives $g_{haa}\approx-6\cot^2\beta$ GeV for $\mu=M_h$, corresponding to BR$(h\to aa)\approx0.4\cot^4\beta$; varying $\mu$ between $\frac12M_h$ and $2m_t$, the branching ratio ranges from $\approx0$ (for $\mu\approx m_t$) to $0.9\cot^4\beta$. Requiring BR$(h\to aa)<0.11$ thus excludes $\tan\beta\lsim1.5$ for $\mu=M_h$, and at most $\tan\beta\lsim1.8$ when $\mu$ is varied, for $M_a<\frac12M_h$, as indicated in Fig.~\ref{fig:reach} for $\mu=M_h$. The bottom and $\tau$ loops, even with $\tan\beta$-enhanced couplings, are negligible: for the Type II parameters of Ref.~\cite{Arcadi:2021zdk}, $\tan\beta=30$--50 and a mixing $\sin\theta=0.5$--0.7, we obtain BR$(h\to aa)\lsim10^{-4}$, confirming the conclusion of that analysis. For the $hZa$ coupling, only the axial-vector coupling of the $Z$ boson to the fermions contributes to the triangle diagrams; the result is again ultraviolet divergent, the divergence being absorbed into the renormalization of the angle $\beta-\alpha$ in eq.~(\ref{eq:ghZa}). In the $\overline{\rm MS}$ scheme with $\mu=M_h$, the top quark loop generates an effective $\cos(\beta-\alpha)_{\rm eff}\approx0.017\cot\beta$, leading to
\begin{eqnarray}
{\rm BR}(h\to Za)&=&\frac{G_FM_h^3}{8\sqrt2\pi\,\Gamma_h}\cos^2(\beta-\alpha)_{\rm eff}\,\lambda^{3/2}\Big(\frac{M_Z^2}{M_h^2},\frac{M_a^2}{M_h^2}\Big) \nonumber \\
& \approx&  4\times10^{-3}\cot^2\beta ,
\label{eq:hZa}
\end{eqnarray}
with $\lambda(x,y)=(1-x-y)^2-4xy$, for a light $a$ boson, and a range $2\times10^{-4}$--$3\times10^{-2}\cot^2\beta$ when $\mu$ is varied as above; this agrees with the ALP effective theory estimate of Ref.~\cite{Bauer:2017nlg}. In the region $\tan\beta\gsim1.5$ allowed by the $h\to aa$ constraint, BR$(h\to Za)\lsim2\times10^{-3}$, and this channel does not provide a significant constraint at present.

\subsection*{4. Yukawa radiation at LEP and FCC-ee}

In $e^+e^-$ collisions, a light $a$ boson without tree-level couplings to gauge bosons is produced only by radiation off final state fermions, $e^+e^-\to\gamma^*,Z^{(*)}\to f\bar fa$ with $f=b,c,\tau$ and $t$. In the alignment limit and with heavy $H$, the contributions $Z^*\to ha,Ha$ are absent and the process directly measures the Yukawa couplings $g_{aff}$, independently of the scalar potential and of the loop-induced interactions. 

This process was first proposed by Peter Zerwas and collaborators for $Z$ boson decays at LEP \cite{Djouadi:1990ms} (and, independently, in Ref.~\cite{Kalinowski:1990ba}), exactly the situation of the Tera-$Z$ run of the FCC-ee that we consider here. Following Ref.~\cite{Djouadi:1990ms}, the Dalitz density of the decay $Z\to f\bar fa$, normalized to the width of the two-body decay $Z\to f\bar f$, reads
\beq
\frac{1}{\Gamma(Z\to f\bar f)}\,\frac{d\Gamma(Z\to f\bar fa)}{dx_1dx_2}=\frac{g_{ffa}^2}{16\pi^2}\left[G_1^a+\frac{\hat a_f^2}{\hat v_f^2+\hat a_f^2}\,G_2^a\right] ,
\label{eq:ZYuk}
\eeq
where $g_{ffa}=(m_f/v)\,g_{aff}$ is the $a f\bar f$ Yukawa coupling, $\hat v_f=(I_f^3-2Q_fs_W^2)/s_{2W}$ and $\hat a_f=I_f^3/s_{2W}$ are the reduced vector and axial-vector $Zff$ couplings, and $x_{1,2}=2E_{f,\bar f}/M_Z$ are the energy fractions of the fermion and antifermion in the $Z$ rest frame. In terms of $x_a=2-x_1-x_2$, $x_{12}=(1-x_1)(1-x_2)$ and the reduced masses $\mu_f=m_f^2/M_Z^2$ and $\mu_a=M_a^2/M_Z^2$, the coefficients $G_1^a$ and $G_2^a$ are given by \cite{Djouadi:1990ms}
\bea
G_1^a &=& \frac{1}{x_{12}}\left[x_a^2-\mu_a\left(\frac{x_a^2}{x_{12}}(1+2\mu_f)+2(x_a-1-\mu_a)\right)\right] , \nnmb \\
G_2^a &=& -\frac{1}{x_{12}}\left[2x_{12}(1+x_a-\mu_a)+2\mu_f(x_a^2+4\mu_a)-4\mu_a(x_a-\mu_a)-6\mu_a\mu_f\frac{x_a^2}{x_{12}}\right] .
\label{eq:F12}
\eea
The coefficient $G_1^a$ describes the radiation off the vector and axial-vector currents, while $G_2^a$ is an additional contribution of the axial-vector current. In the limit $\mu_f,\mu_a\to0$, they reduce to $G_1^a=x_a^2/x_{12}$ and $G_2^a=-2(1+x_a)$ as for a CP-even state, as a consequence of chiral symmetry; the differences between the CP-odd and CP-even cases appear through the mass terms.

At higher energies, the process was extended to $e^+e^-\to\gamma^*,Z^*\to f\bar fa$, including the radiation off top quarks \cite{Djouadi:1991tk,Djouadi:1992mpla}. The photon exchange and the $\gamma Z$ interference then contribute and, with $\sigma_0=4\pi\alpha^2/3s$ and $N_c$ the color factor, the Dalitz density reads
\bea
\frac{d\sigma}{dx_1dx_2} &=& N_c\frac{\sigma_0}{4\pi}\left\{\left[Q_e^2Q_f^2+\frac{2Q_eQ_f\hat v_e\hat v_f}{1-M_Z^2/s}+\frac{(\hat v_e^2+\hat a_e^2)(\hat v_f^2+\hat a_f^2)}{(1-M_Z^2/s)^2}\right]G_1^a \right. \nnmb \\
&& \left. +\frac{\hat v_e^2+\hat a_e^2}{(1-M_Z^2/s)^2}\,\hat a_f^2G_2^a\right\}\frac{g_{ffa}^2}{4\pi} ,
\label{eq:sigYuk}
\eea
where the coefficients $G_{1,2}^a$ are those of eq.~(\ref{eq:F12}), with now $x_{1,2}=2E_{f,\bar f}/\sqrt s$, $\mu_f=m_f^2/s$ and $\mu_a=M_a^2/s$; near the $Z$ pole, the width is included by the substitution $M_Z^2\to M_Z^2-iM_Z\Gamma_Z$, and the real part of the propagator is taken in the interference term. On the $Z$ pole, the ratio of eq.~(\ref{eq:sigYuk}) to $\sigma(e^+e^-\to f\bar f)$ reproduces eq.~(\ref{eq:ZYuk}). The running mass $\bar m_f$ at the scale $M_Z$ or $\sqrt s$ is used in the Yukawa couplings of the $b$ and $c$ quarks, and the pole mass in the kinematics and in the top Yukawa coupling. We checked our results against MadGraph5\_aMC@NLO \cite{Alwall:2014hca} at the 1\% level.

\begin{figure}[!h]
\centering
\includegraphics[width=0.7\linewidth]{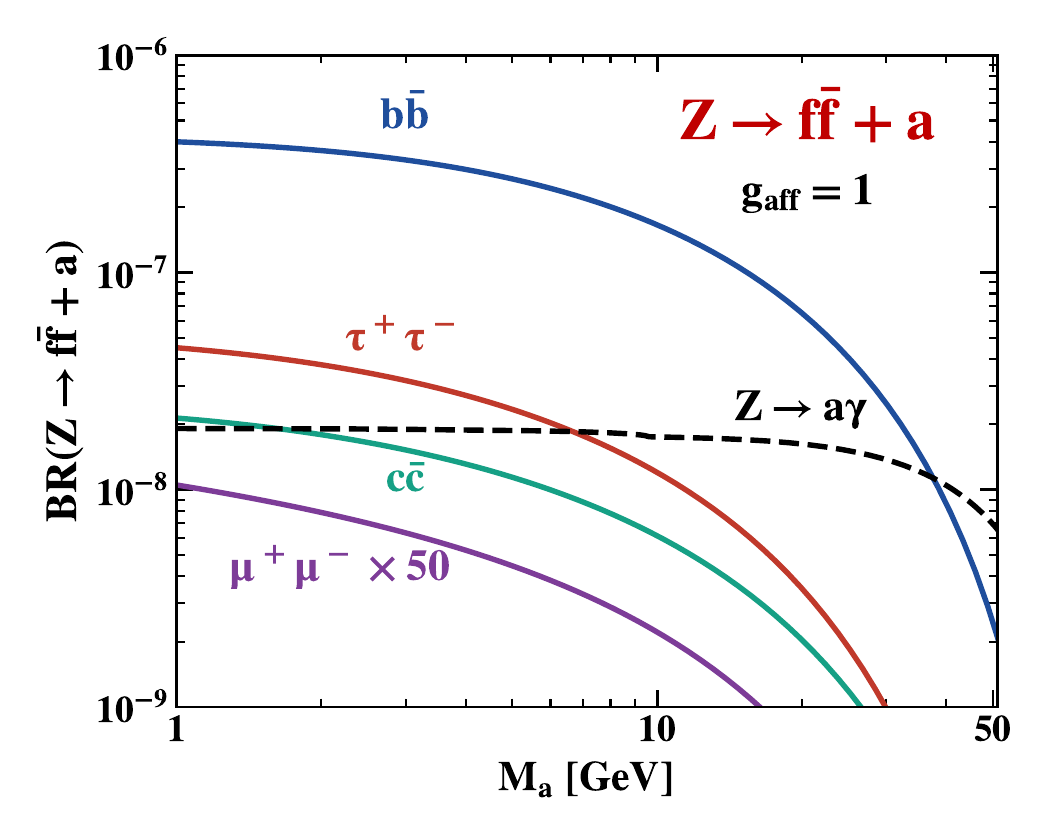}
\vspace*{-5mm}
\caption{Branching ratios of the decays $Z\to b\bar ba$, $\tau^+\tau^-a$, $c\bar ca$ (the latter for information) and $\mu^+\mu^-a$ (multiplied by 50) as a function of $M_a$ for unit reduced Yukawa couplings, compared to the loop-induced decay $Z\to a\gamma$ for $g_{aff}=1$ for all fermions.}
\label{fig:eeZ}
\vspace*{-3mm}
\end{figure}

The branching ratios BR$(Z\to f\bar fa)$ are shown in Fig.~\ref{fig:eeZ} for unit couplings. For $f=b$, the ratio $\Gamma(Z\to b\bar ba)/\Gamma(Z\to b\bar b)$ is $2.7\times10^{-6}$, $1.1\times10^{-6}$, $1.7\times10^{-7}$ and $1.6\times10^{-8}$ at $M_a=1$, 10, 30 and 50 GeV, while it is two to ten times smaller for $\tau$ leptons. The $c\bar ca$ channel is shown only for information, as it is unlikely to be detectable. The $\mu^+\mu^-a$ channel, shown multiplied by 50, is two orders of magnitude smaller, with BR$(Z\to\mu^+\mu^-a)\approx 2\times10^{-10}$ $(4\times10^{-11})$ for $M_a=1$ (10) GeV, but its clean final state, a muon pair recoiling against the $a$ boson, makes it a direct probe of the Yukawa couplings to the second generation. In the Type I and Y configurations, where $g_{a\mu\mu}=-\cot\beta$, about $10^4$ ($10^5$) events would be produced at the Tera-$Z$ for $\tan\beta=0.3$ (0.1) and a light $a$ boson. 

For comparison, the figure also shows the loop-induced decay $Z\to a\gamma$ of eq.~(\ref{eq:Zgam}) in the same model with $g_{aff}=1$ for all fermions: with BR$(Z\to a\gamma)\approx 2\times10^{-8}$ for $M_a\lsim 10$ GeV, it is more than one order of magnitude smaller than BR$(Z\to b\bar ba)$ for light $a$ bosons, becoming comparable only for $M_a\gsim 35$ GeV where the three-body phase space closes; moreover, it grows much more slowly with $\tan\beta$ than the Yukawa radiation, by a factor of about 40 between $\tan\beta=1$ and 50 in the Type II configuration compared to 2500 for $Z\to b\bar ba$.

\begin{figure}[!h]
\centering
\includegraphics[width=0.5\linewidth]{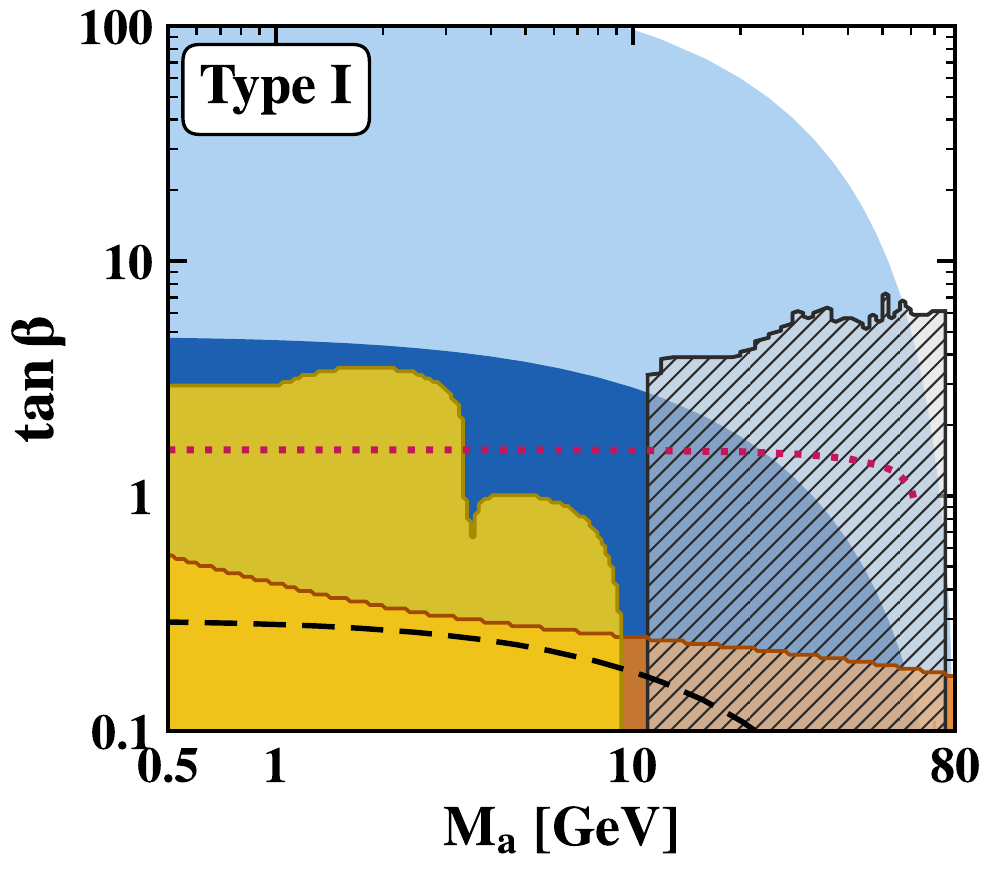}~\includegraphics[width=0.5\linewidth]{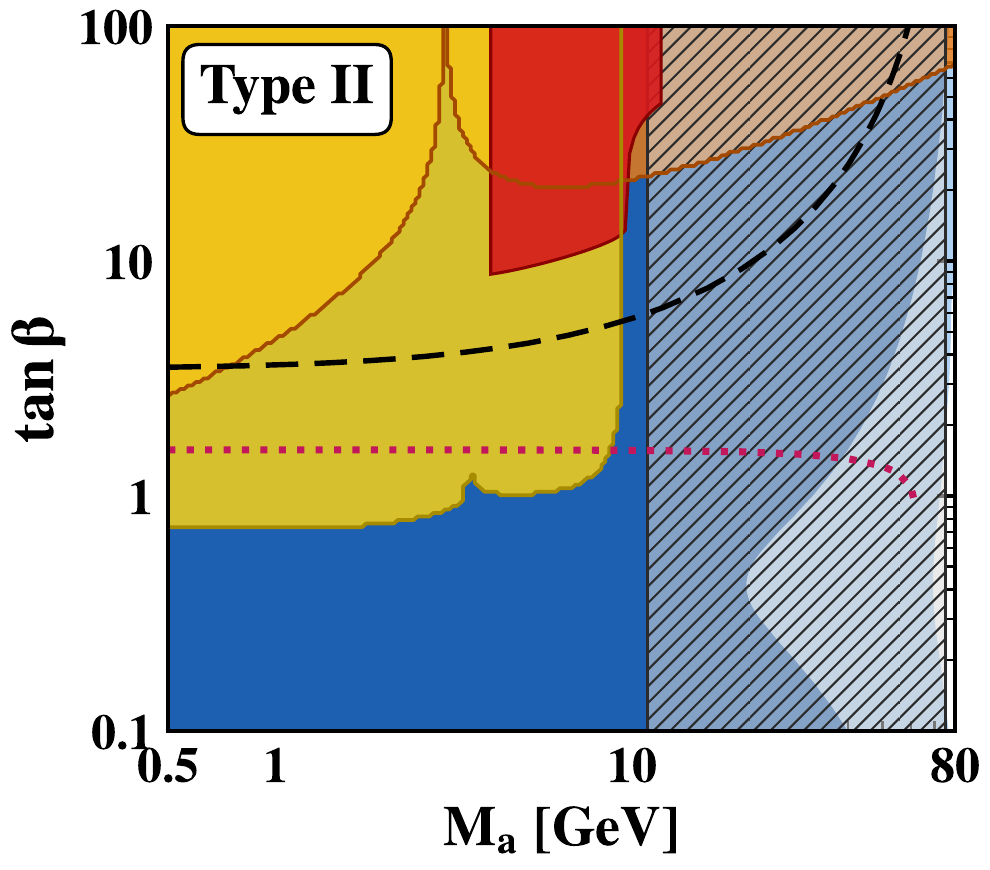}\\[1mm]
\includegraphics[width=0.5\linewidth]{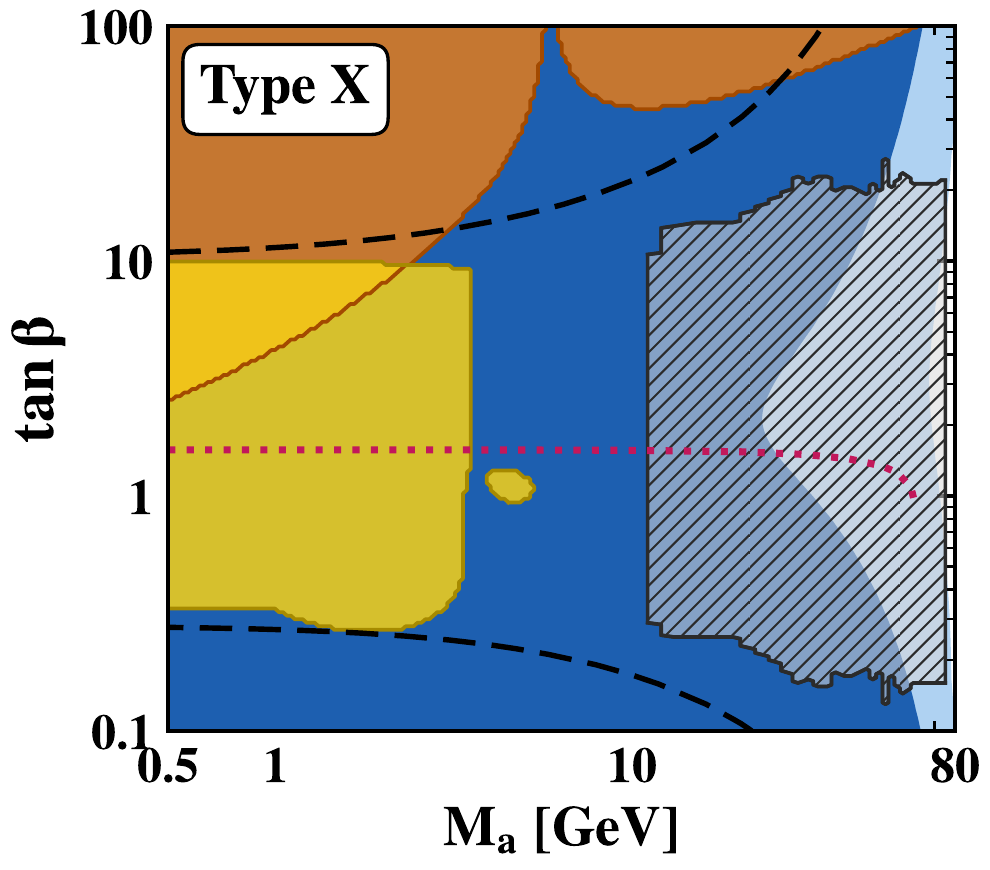}~\includegraphics[width=0.5\linewidth]{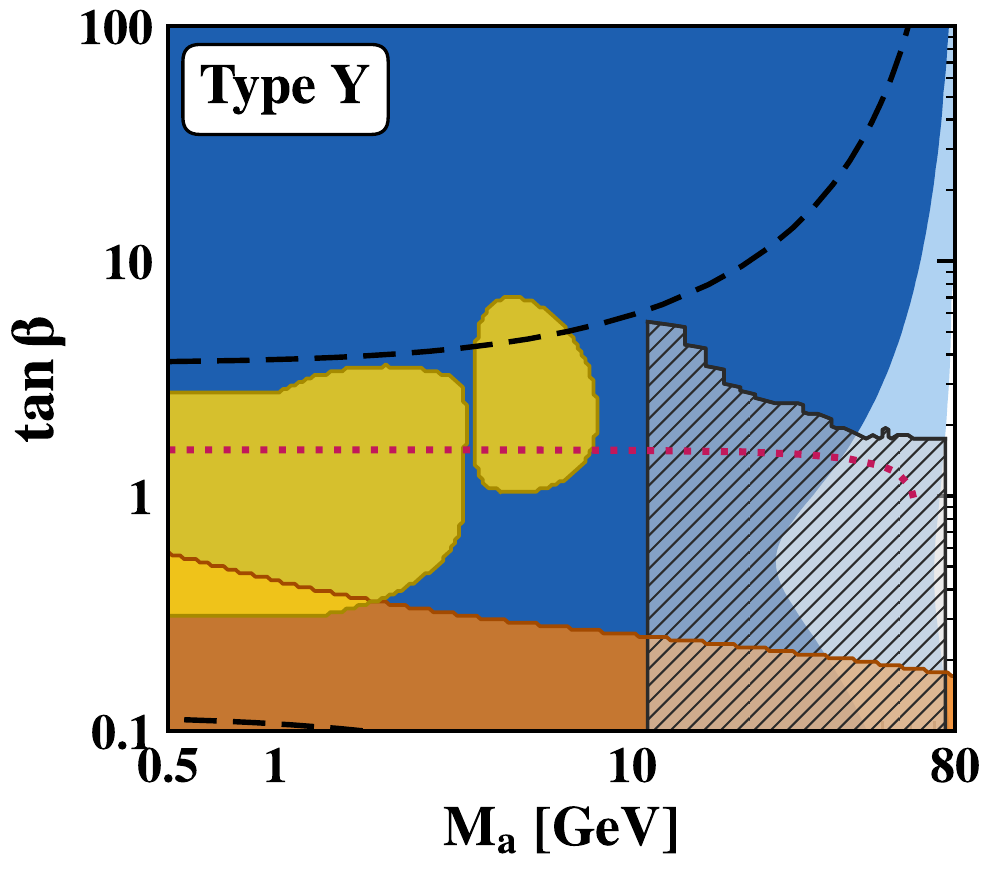}\\[1mm]
\includegraphics[width=0.92\linewidth]{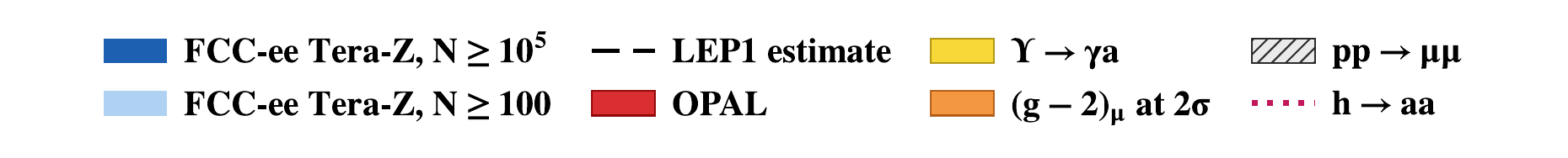}
\vspace*{-2mm}
\caption{Sensitivity of $Z\to f\bar fa$ ($f=b,\tau,c$) in the $[M_a,\tan\beta]$ plane for the four Yukawa configurations. The dark (light) blue areas correspond to at least $1.1\times10^5$ (100) produced events with $5\times10^{12}$ $Z$ bosons at the FCC-ee Tera-$Z$ run, the dashed lines to 100 events at LEP1 and the red area to the reinterpreted OPAL limit. Also shown are the regions excluded by the radiative $\Upsilon\to\gamma a$ decays (yellow), by $(g-2)_\mu$ at the $2\sigma$ level (orange) and by the LHC searches for $pp\to a\to\mu^+\mu^-$ \cite{CMS:2019buh,LHCb:2020ysn} (hatched grey); the dotted line shows the lower bound on $\tan\beta$ from $h\to aa$ at one loop with $\mu=M_h$; the flavor constraints, which depend on $M_{H^\pm}$, are not shown. All regions are for $\xi=1$; for $\xi<1$, they follow from the replacement $g_{aff}\to\xi\,g_{aff}$.}
\label{fig:reach}
\vspace*{-3mm}
\end{figure}

At LEP1, about $1.7\times10^7$ $Z$ bosons were collected and the process has been searched for by the ALEPH, OPAL and DELPHI collaborations \cite{ALEPH:1996yuk,OPAL:2001yuk,DELPHI:2004ext}. OPAL obtained the limits $|g_{abb}|<8.5$--13.6 for $M_a=4$--12 GeV in the channel $Z\to b\bar ba\to b\bar b\tau^+\tau^-$ assuming BR$(a\to\tau^+\tau^-)=1$ \cite{OPAL:2001yuk}. With our rates and the $4\times10^6$ $Z$ bosons recorded by OPAL, this corresponds to 90--100 produced signal events. In the mALm, the limit applies to the Type II configuration and excludes $\tan\beta\gsim10$--15 in this mass range, as shown by the red area in Fig.~\ref{fig:reach}; assuming the same sensitivity for the combination of the four experiments, one obtains the indicative dashed lines of the figure.

At the FCC-ee, about $5\times10^{12}$ $Z$ bosons are expected \cite{FCC:2018evy,FCC:2025lpp}. For unit couplings, this corresponds to $8.4\times10^5$, $1.3\times10^5$ and $1.2\times10^4$ produced $Z\to b\bar ba$ events for $M_a=10$, 30 and 50 GeV. To estimate the sensitivity, we anchor it to the OPAL search and consider two extreme assumptions: in the optimistic one, the search remains background free and about 100 produced events are needed; in the conservative one, the background scales with the number of $Z$ bosons and $100\times(5\times10^{12}/4\times10^6)^{1/2}\approx1.1\times10^5$ events are needed. The bottom Yukawa coupling is then probed down to $g_{abb}\approx0.01$--0.36 at $M_a=10$ GeV and 0.03--0.9 at 30 GeV, and the $\tau$ Yukawa coupling down to $g_{a\tau\tau}\approx0.04$--1.4 at 10 GeV. 

As shown in Fig.~\ref{fig:reach}, the radiation off bottom quarks and $\tau$ leptons covers the large $\tan\beta$ region in the Type II, X and Y configurations, while the radiation off charm quarks, with $g_{acc}=\cot\beta$, covers the small $\tan\beta$ region. For $M_a\lsim20$ GeV the whole range $0.1\le\tan\beta\le100$ is probed in these three types, even in the conservative case, while a band at intermediate $\tan\beta$ remains at higher masses. In the Type I case, in which all couplings are suppressed by $\cot\beta$, the reach extends to $\tan\beta\approx3$--5 conservatively and to $\tan\beta\approx100$ optimistically. 

For comparison, the figure also displays the present constraints at low masses.\footnote{The analogous process $e^+e^-\to\mu^+\mu^-a$ with $a\to\tau^+\tau^-$ has been searched for by Belle II at $\sqrt s=10.58$ GeV, with upper limits of 0.7--24 fb on the cross section times branching ratio for $3.6\le M_a\le 10$ GeV~\cite{Belle-II:2023ueh}. We obtain $\sigma(e^+e^-\to\mu^+\mu^-a)\approx 3\times10^{-4}\,g_{a\mu\mu}^2$ fb at $M_a=4$ GeV, falling rapidly with $M_a$, so that only $\tan\beta\gsim50$ is probed near 4 GeV in the Type II and X configurations, a region already excluded by $(g-2)_\mu$. At the Tera-$Z$, BR$(Z\to\mu^+\mu^-a)\approx 10^{-10}g_{a\mu\mu}^2$ for a light $a$ boson, i.e. about $500$--$1000\,g_{a\mu\mu}^2$ events, but the $Z\to\tau^+\tau^-a$ rate is larger by a factor $(m_\tau/m_\mu)^2\approx 250$ in these configurations.} The radiative $\Upsilon$ decays, evaluated with the Wilczek formula \cite{Wilczek:1977zn}, the partonic $a$ branching ratios and representative upper limits of $10^{-6}$ for BR$(\Upsilon\to\gamma a)\times$BR$(a\to\mu^+\mu^-)$ and $3\times10^{-5}$ for the $\tau^+\tau^-$ channel \cite{CLEO:2008ead,BaBar:2009mumu,BaBar:2009tautau,BaBar:2012tau1S}, exclude $\tan\beta\gsim1$ in the Type II case and small $\tan\beta$ values in the other cases for $M_a\lsim9$ GeV. The $(g-2)_\mu$ constraint, obtained from the one-loop and Barr--Zee contributions \cite{Abe:2015oca,Chun:2016hzs} and the $2\sigma$ range $-89\times10^{-11}<\Delta a_\mu<165\times10^{-11}$ \cite{Muong2:2025final,Aliberti:2025wp}, excludes large $\tan\beta$ values in the Type II and X configurations, where $g_{a\mu\mu}=\tan\beta$, and small values $\tan\beta\lsim0.3$--0.5 in the Type I and Y ones. The flavor constraints from $B\to Ka$, $K\to\pi a$ and $B_s\to\mu^+\mu^-$ involve charged Higgs loops and depend on $M_{H^\pm}$; they mostly affect the small $\tan\beta$ region for $M_a\lsim 5$ GeV and are not shown. The LHC dimuon searches discussed in section 3 exclude the Type II configuration entirely for $11\lsim M_a\lsim75$ GeV, as well as small $\tan\beta$ values in the other configurations. 

The FCC-ee sensitivity nevertheless extends far beyond all these constraints: it covers the remaining large $\tan\beta$ regions of the Type I, X and Y configurations above the $\Upsilon$ mass and, in the Type II case, the windows below 11 GeV and above 75 GeV, including the region below the $\Upsilon$ mass that is otherwise probed only by radiative $\Upsilon$ decays. These numbers refer to produced events and a realistic analysis of the $4b$, $2b2\tau$, $4\tau$ and $2\tau2\mu$ final states is needed, but the gain of more than five orders of magnitude in the number of $Z$ bosons makes the Yukawa radiation process a very powerful probe of a light pseudoscalar.

\begin{figure}[!h]
\centering
\includegraphics[width=0.49\linewidth]{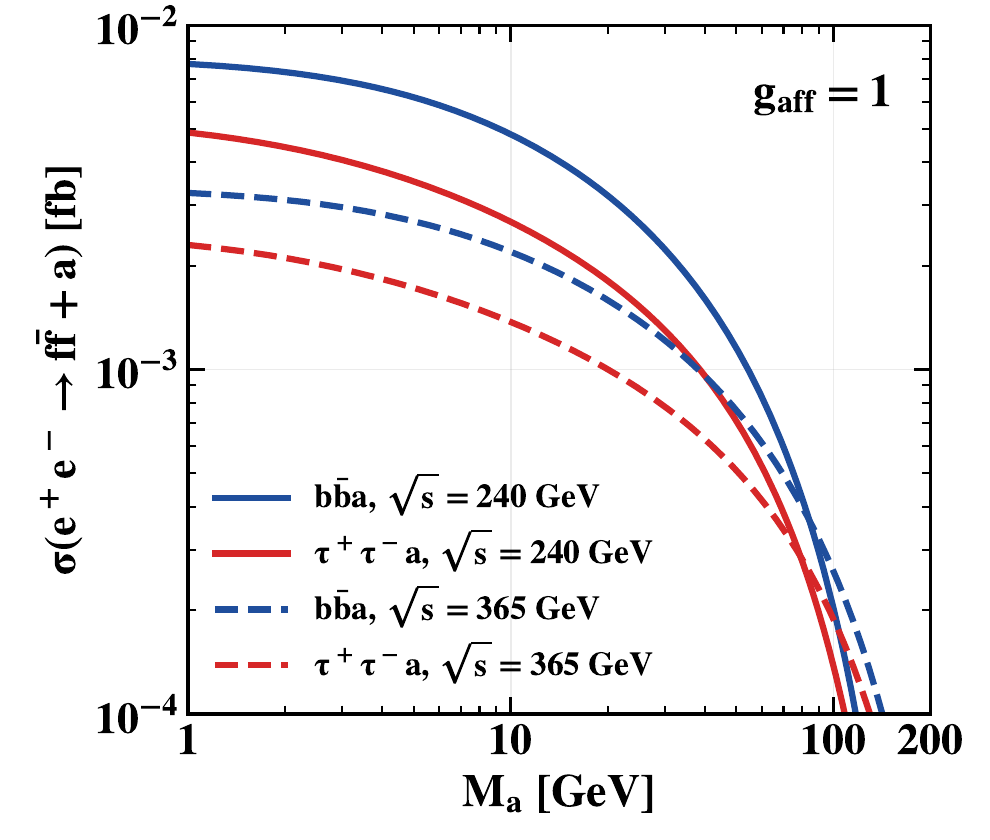}~\includegraphics[width=0.49\linewidth]{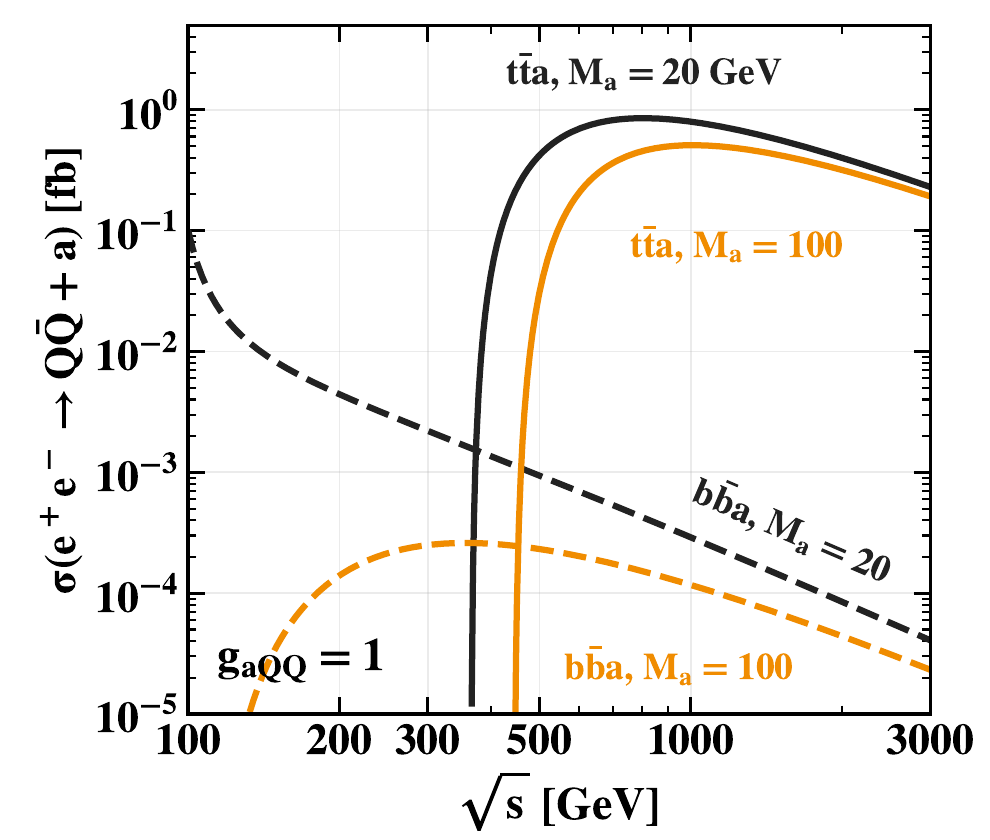}
\vspace*{-2mm}
\caption{Left: $\sigma(e^+e^-\to b\bar ba,\tau^+\tau^-a)$ at $\sqrt s=240$ and 365 GeV as a function of $M_a$ for unit couplings. Right: $\sigma(e^+e^-\to t\bar ta)$ and $\sigma(e^+e^-\to b\bar ba)$ as a function of $\sqrt s$ for $M_a=20$ and 100 GeV and unit couplings.}
\label{fig:eehigh}
\vspace*{1mm}
\end{figure}

At higher energies, the rates are much smaller, as shown in Fig.~\ref{fig:eehigh}. Away from the $Z$ pole, the $b\bar ba$ cross section drops like $1/s$: at $\sqrt s=240$ GeV, the 5 ab$^{-1}$ of data planned at the FCC-ee would give only about 40 events times $g_{abb}^2$ for a light $a$ boson. The radiation off top quarks at $\sqrt s=365$ GeV is possible only for $M_a\lsim20$ GeV and leads to at most 20 events times $\cot^2\beta$, as near threshold the $t\bar ta$ system is produced in a P-wave and the cross section rises only like $\rho^3$ with $\rho=1-(2m_t+M_a)/\sqrt s$ \cite{BhupalDev:2007ftb}. At a linear collider with $\sqrt s=500$ GeV--1 TeV, $\sigma(e^+e^-\to t\bar ta)$ reaches 0.5--0.8 fb for $g_{att}=1$ and would probe values $\cot\beta\gsim1$ with a few ab$^{-1}$. 

\subsection*{5. Conclusions}

We have studied a minimal axion-like model, the mALm, for a light pseudoscalar boson whose only tree-level interactions are the Yukawa couplings of the CP-odd Higgs boson of a 2HDM in the Type I, II, X or Y configurations, all its couplings to gauge bosons being generated by fermion loops. It is the smallest renormalizable field content that couples a light pseudoscalar to SM fermions and it depends only on $M_a$ and $\tan\beta$. Up to an overall mixing factor $\xi\le1$, which leaves the branching ratios unchanged, it describes the light pseudoscalar of the main extensions of the SM in which all other new states are heavy: the 2HD+a model and the 2HDM with a complex singlet with $\xi\approx0.5$--0.9 and, in particular, the NMSSM, in which a light singlet-like state arises naturally from approximate $R$ or Peccei--Quinn symmetries; the pure 2HDM realization, $\xi=1$, survives in narrow windows. 
Our results therefore apply, up to a simple rescaling, to a large class of models.

The model is compatible with the electroweak precision data if the heavy $H$ and $H^\pm$ states are nearly degenerate, and a large part of its parameter space survives the present constraints. The radiative $\Upsilon$ decays and $(g-2)_\mu$ exclude some regions of $\tan\beta$ below the $\Upsilon$ mass, while the LHC dimuon searches, which benefit from a gluon-fusion rate that remains large down to masses of 1 GeV, exclude the Type II configuration entirely for $11\lsim M_a\lsim75$ GeV. The other configurations are much less constrained: only the regions $\tan\beta\lsim2$--6 in the Type I and Y configurations, where the muon coupling is suppressed by $\cot\beta$, and $0.2\lsim\tan\beta\lsim15$--22 in the Type X configuration, where the production rate is suppressed by $\cot^2\beta$, are excluded, so that large values of $\tan\beta$ remain allowed in these three configurations. The loop-induced couplings to gauge bosons are, in contrast, so small that the decays into massive gauge bosons and the decay $Z\to a\gamma$ are irrelevant in practice.

The most constraining process is the radiation of the $a$ boson off heavy fermions in $Z$ decays, $Z\to f\bar fa$, proposed long ago by Peter Zerwas and collaborators. It directly measures the Yukawa couplings, independently of the scalar potential and of the loop-induced interactions, and is more than one order of magnitude larger than $Z\to a\gamma$ for light $a$ states. We have reinterpreted the LEP constraints in this channel and shown that the Tera-$Z$ run of the FCC-ee, with more than five orders of magnitude more $Z$ bosons than LEP, will do the best job: it will probe the $b$ and $\tau$ Yukawa couplings down to values of order $10^{-2}$--$10^{-1}$, covering the whole range $0.1\le\tan\beta\le100$ for $M_a\lsim20$ GeV in the Type II, X and Y configurations and most of the $[M_a,\tan\beta]$ plane up to a few tens of GeV, well beyond all present constraints, and down to values $\xi\tan\beta\sim10^{-2}$--$10^{-1}$ in the NMSSM. A dedicated experimental analysis of these final states at the FCC-ee is therefore highly desirable.\bigskip

\noindent {\bf Note added}: After this work was completed, the review of Ref.~\cite{Gori:2026axion} appeared, which surveys heavy QCD axions and axion-like particles in the MeV--GeV mass range in the EFT approach, with emphasis on astrophysical and low-energy probes. Our analysis of a minimal renormalizable model, and in particular of the Yukawa radiation process in $Z$ decays at LEP and at the FCC-ee, which is not discussed there, is complementary to it.\bigskip

\noindent {\bf Acknowledgements}:
A.D. is supported by the Spanish grant PID2024-161668NB-I00 and thanks  CERN for hospitality.
We thank Claude (Anthropic) for valuable technical help.  A.D. dedicates this paper to the memory of his dear friend and collaborator Peter Zerwas, who passed away this week. Ref.~\cite{Djouadi:1990ms}, on which the main part of this paper is based, was the first of the long series of papers on Higgs phenomenology that they wrote together (and, as Peter liked to joke, the only one in which his name was not the last in the list of authors).

\subsection*{Appendix: realizations of the mALm and their viability}
\setcounter{equation}{0}
\renewcommand{\theequation}{A.\arabic{equation}}

In this appendix, we discuss the main extensions of the SM in which the light pseudoscalar of the mALm appears, the conditions under which its tree-level coupling to the SM-like Higgs boson can be suppressed, and whether these realizations survive the present theoretical and experimental constraints. The results are summarized at the end and in Table~\ref{table:realizations}.

In the extensions of the 2HDM with an additional singlet, the light CP-odd state is a mixture of the doublet field $A_0$ and of the singlet field $a_S$,
\beq
a=\xi A_0+\sqrt{1-\xi^2}\,a_S ,
\label{eq:xi}
\eeq
with $\xi=\sin\theta$ in the 2HD+a model and $\xi=\cos\theta_A$ in the NMSSM. As only the doublet component couples to fermions, all the couplings of eq.~(\ref{eq:Lyuk}) are multiplied by $\xi$, and so are the loop-induced couplings to gauge bosons, which are generated by the same fermions. The branching ratios of the $a$ boson are thus independent of $\xi$, all production rates scale like $\xi^2$, and the results of this paper, given for $\xi=1$, apply for $\xi<1$ with $g_{aff}\to\xi\,g_{aff}$. The exceptions are the $hZa$ coupling, which is proportional to $\xi\cos(\beta-\alpha)$ and vanishes in the alignment limit, and the $haa$ coupling, which receives contributions from the singlet interactions. We now discuss the various realizations.

\underline{The 2HDM ($\xi=1$)}.\\ 
In the pure 2HDM, the CP-odd state of the doublets is the light state itself, $\xi=1$, and the mALm is obtained in the alignment limit with heavy $H$ and $H^\pm$ states. Three conditions must then be fulfilled. First, the contribution of the heavy states to the $T$ parameter, eq.~(\ref{eq:T}), must be small: as discussed in section 2, it vanishes for $M_{H^\pm}=M_H$, independently of $M_a$, as a consequence of a twisted custodial symmetry, and a light $a$ state is compatible with the electroweak precision data if the $H$ and $H^\pm$ states are degenerate in mass within about 10--30 GeV, which we assume in the following.

Second, the tree-level $haa$ coupling of eq.~(\ref{eq:ghaa}) must vanish, which requires
\beq
M^2=\frac{m_{12}^2}{\sin\beta\cos\beta}\simeq M_a^2+\frac12M_h^2\approx(90~{\rm GeV})^2 ,
\label{eq:Mcancel}
\eeq
with a tuning of $m_{12}^2$ at the percent level to satisfy BR$(h\to aa)<0.11$. 

Third, the quartic couplings of eq.~(\ref{eq:lambdas}), which grow like $(M_H^2-M^2)\tan^2\beta/v^2$ for this value of $M$, must remain perturbative. Requiring the eigenvalues of the tree-level scattering matrix to satisfy $|{\rm Re}\,a_0|<\frac12$, we obtain the upper limits $M_H=M_{H^\pm}\lsim700$, 475, 360, 250, 165 and 115 GeV for $\tan\beta=1$, 1.5, 2, 3, 5 and 10, respectively; with the looser condition $|a_0|<1$, they become 1000, 670, 510, 345, 220 and 135 GeV. The mALm is thus realized in the 2HDM only for $\tan\beta$ values of order unity and $H,H^\pm$ masses of a few hundred GeV.

In the Type II and Y configurations, the bound $M_{H^\pm}\gsim580$ GeV from $B\to X_s\gamma$ \cite{Misiak:2017bgg} leaves only a narrow window at $\tan\beta\approx1$ with $M_H\approx M_{H^\pm}\approx580$--700 GeV (up to about 1 TeV and $\tan\beta\approx1.5$ with the looser unitarity condition). In the Type I and X configurations, there is no such bound and the $H$ and $H^\pm$ states can be as heavy as the unitarity limits above. For $\tan\beta\approx1$--3, they can be heavier than about 200 GeV and thus beyond the reach of LEP, where the process $e^+e^-\to Ha$ is then kinematically closed, and of the searches for $H^\pm\to W^\pm a$, which target light charged Higgs bosons produced in top quark decays. They remain constrained by flavor physics and by the LHC searches for $H\to Za\to\ell^+\ell^-b\bar b$, which cover the range $M_a\ge30$ GeV \cite{CMS:2019ogx}, the $HZa$ coupling of eq.~(\ref{eq:ghZa}) being maximal in the alignment limit; for lighter $a$ states, which decay into $\tau^+\tau^-$ and $c\bar c$ pairs, no dedicated search is available. 

These conclusions agree with previous analyses of light pseudoscalars in the 2HDM. Scans of the Type I and Type II models have shown that states with $M_a<\frac12M_h$ are phenomenologically viable in a narrow band of the parameter space around the line $g_{haa}=0$ \cite{Bernon:2014nxa,Bernon:2015qea}, which corresponds to eq.~(\ref{eq:Mcancel}). In the Type X configuration, a light $a$ boson with heavy and degenerate $H$ and $H^\pm$ states was the favored 2HDM explanation of the former $(g-2)_\mu$ anomaly, the constraints from the electroweak precision data being evaded for $M_{H^\pm}\approx M_H$ in the alignment limit \cite{Broggio:2014mna,Wang:2014sda,Abe:2015oca,Chun:2016hzs,Jueid:2021avn}; in these analyses, the $haa$ coupling is treated as a free parameter and tuned to small values. In the Type I configuration at large $\tan\beta$, the $a$ boson can be long-lived, and the LHC searches for displaced vertices exclude a large part of the parameter space for $M_a\gsim10$ GeV when the $H$ and $H^\pm$ states are light enough to be produced in association with it \cite{Wang:2025dvj}. Finally, the global Bayesian fit of the aligned 2HDM of Ref.~\cite{Coutinho:2024zyp} finds a viable region for a CP-odd state with $69\lsim M_A\lsim125$ GeV and heavy, nearly degenerate $H$ and $H^\pm$ states with masses of 200--500 GeV; lighter states are excluded there by $h\to AA$ decays, as the tuned region in which the $hAA$ coupling vanishes has a negligible weight in a fit with flat priors. A detailed analysis of these windows is beyond the scope of this paper, but they show that the pure 2HDM realization of the mALm, although strongly constrained, is not excluded.

\underline{The 2HD+a model}.\\ 
The 2HD+a model was introduced as a renormalizable framework for dark matter searches at the LHC, in which the pseudoscalar singlet also couples to a fermionic dark matter particle, assumed to be heavy here, and it has been adopted as one of the benchmark models of the LHC Dark Matter Working Group \cite{Abe:2018bpo}; see also Refs.~\cite{Arcadi:2019lka,Arcadi:2026aau}. The pseudoscalar singlet $a_S$ couples to the two doublets through the terms \cite{Ipek:2014gua,Bauer:2017ota}
\beq
V_P=\frac12m_P^2a_S^2+a_S\big(ib_P\Phi_1^\dagger\Phi_2+{\rm h.c.}\big)+a_S^2\big(\lambda_{P1}\Phi_1^\dagger\Phi_1+\lambda_{P2}\Phi_2^\dagger\Phi_2\big) .
\label{eq:VP}
\eeq
The trilinear term mixes $a_S$ with $A_0$ and, in terms of the masses $M_a$ and $M_A$ of the two physical states, $b_P=(M_A^2-M_a^2)\,\xi\sqrt{1-\xi^2}/v$. In the alignment limit, we obtain
\beq
g_{haa}=\frac{1}{v}\Big[\xi^2\big(M_h^2+2M_a^2-2M^2\big)+2(1-\xi^2)\,v^2\tilde\lambda_P\Big] ,
\label{eq:ghaa2HDa}
\eeq
which reduces to eq.~(\ref{eq:ghaa}) for $\xi=1$ and where we have introduced the effective portal coupling
\beq
\tilde\lambda_P=\lambda_{P1}\cos^2\beta+\lambda_{P2}\sin^2\beta .
\label{eq:lamP}
\eeq
For $M\approx M_H$, the coupling can be cancelled by a positive portal coupling
\beq
\tilde\lambda_P=\frac{\xi^2}{1-\xi^2}\,\frac{2M^2-M_h^2-2M_a^2}{2v^2} ,
\label{eq:lamPcancel}
\eeq
which grows without bound when $\xi\to1$. Requiring $\tilde\lambda_P\le3$ ($4\pi$), one obtains $\xi\lsim0.58$ (0.83) for $M=600$ GeV and $\xi\lsim0.83$ (0.95) for $M=300$ GeV. The light pseudoscalar of this model is thus described by the mALm with $\xi\approx0.5$--0.9, the value $\xi=1$ being an upper limit. Light pseudoscalars in this model have been confronted with the LHC data in Refs.~\cite{Haisch:2018kqx,Argyropoulos:2022ezr,Arcadi:2022lpp}, which find viable regions of parameter space for $M_a\lsim100$ GeV and moderate values of $\xi$.

\underline{The 2HDM with a complex singlet}.\\ 
The CP-odd component of a complex singlet $S$ mixes with $A_0$ through a term $S\,\Phi_1^\dagger\Phi_2+{\rm h.c.}$ \cite{Curtin:2013fra}, as in the 2HD+a model, and the $haa$ coupling is again given by eq.~(\ref{eq:ghaa2HDa}), with $\tilde\lambda_P$ replaced by the corresponding combination of the $|S|^2\Phi_i^\dagger\Phi_i$ couplings. There are two differences. First, the light state can be the pseudo-Goldstone boson of a global $U(1)$ symmetry under which $S$ is charged, which makes a small $M_a$ technically natural, as in the NMSSM. Second, the CP-even component of $S$ is an additional scalar state, whose mixing with the $h$ boson must be small to preserve its SM-like couplings and which would otherwise contribute to the $haa$ coupling. With this proviso, the same range $\xi\approx0.5$--0.9 applies, and the model has been studied as a benchmark for exotic decays of the SM-like Higgs boson \cite{Curtin:2013fra}.

\underline{The NMSSM}.\\ 
The NMSSM is probably the best motivated framework for the mALm. In its $Z_3$-invariant version, the $\mu$ term of the MSSM is generated dynamically by the superpotential \cite{Ellwanger:2009dp}
\beq
W=\lambda\,\hat S\,\hat H_u\cdot\hat H_d+\frac{\kappa}{3}\hat S^3 ,
\label{eq:WNMSSM}
\eeq
supplemented by the soft terms $\lambda A_\lambda SH_u\cdot H_d+\frac13\kappa A_\kappa S^3$, and the singlet vev $s$ generates an effective $\mu_{\rm eff}=\lambda s$ of the order of the electroweak scale. In the basis of the doublet state $A_0$ and of the singlet state $a_S$, after removal of the Goldstone boson, the CP-odd mass matrix reads \cite{Ellwanger:2009dp}
\bea
{\cal M}^2_{11}&=&\frac{2\lambda s\,(A_\lambda+\kappa s)}{\sin2\beta}\equiv M_A^2 , \quad 
{\cal M}^2_{12}=\lambda\,(A_\lambda-2\kappa s)\,\frac{v}{\sqrt2} , \nnmb \\
{\cal M}^2_{22}&=&\lambda\,(A_\lambda+4\kappa s)\,\frac{v^2\sin2\beta}{4s}-3\kappa A_\kappa s ,
\label{eq:MPNMSSM}
\eea
with $v=246$ GeV. The lighter eigenstate, $a_1=\cos\theta_A\,A_0+\sin\theta_A\,a_S$, couples to fermions as the CP-odd state of a Type II 2HDM, multiplied by $\xi=\cos\theta_A$, and is thus described by the mALm in the Type II configuration.

A light $a_1$ state arises naturally in two limits in which the Higgs potential has an approximate global symmetry \cite{Dobrescu:2000jt,Ellwanger:2009dp,Dermisek:2005ar}. In the $R$-symmetry limit $A_\lambda,A_\kappa\to0$, and in the Peccei--Quinn symmetry limit $\kappa\to0$, the determinant of the matrix of eq.~(\ref{eq:MPNMSSM}) vanishes and $a_1$ is the massless Goldstone boson of the symmetry; its mass is then generated by the small soft terms $A_\lambda$ and $A_\kappa$ or by the small coupling $\kappa$, and is technically natural. In both limits, the mixing angle is fixed by the null eigenvector of eq.~(\ref{eq:MPNMSSM}),
\beq
\xi=\cos\theta_A\simeq c\,\frac{v}{\sqrt2\,s}\sin2\beta=c\,\frac{\lambda v}{\sqrt2\,\mu_{\rm eff}}\sin2\beta , \quad c=1\ (R) , \ \ c=\frac12\ ({\rm PQ}) ,
\label{eq:xiNMSSM}
\eeq
up to a sign and to corrections of order $v^2/s^2$. The light state is therefore mostly singlet-like, and its Yukawa couplings to bottom quarks and $\tau$ leptons are
\beq
g_{abb}=g_{a\tau\tau}=\xi\tan\beta\simeq\sqrt2\,c\,\frac{\lambda v}{\mu_{\rm eff}}\sin^2\beta ,
\label{eq:gabbNMSSM}
\eeq
which no longer grow with $\tan\beta$. With $\lambda\lsim0.7$, as required by perturbativity up to the GUT scale, and $\mu_{\rm eff}\gsim100$ GeV, as required by the LEP chargino searches, one obtains $\xi\tan\beta\lsim2.4$ $(1.2)$ in the $R$ (PQ) limit, while the couplings to up-type quarks, $\xi\cot\beta$, are further suppressed. The NMSSM thus populates the region $g_{abb}=g_{a\tau\tau}\lsim1$ of the Type II model, which is largely beyond the reach of LEP, but well within that of the Tera-$Z$ run of the FCC-ee, which probes $g_{abb}$ down to $0.01$--0.36 at $M_a=10$ GeV, as shown in section 4.

A light doublet-like state with $\xi\to1$ is not possible in the NMSSM, as it would imply a light charged Higgs boson, $M_{H^\pm}^2\approx M_{A_0}^2+M_W^2-\frac12\lambda^2v^2$, which is excluded by the LHC searches and by $B$ physics. The $ha_1a_1$ coupling is not fixed by $M_a$ and $\xi$ but depends on $\lambda,\kappa,A_\lambda$ and $A_\kappa$; it is constrained by the Higgs signal strengths and by the searches for $h\to a_1a_1$ in the $4\tau$, $2b2\tau$, $2b2\mu$ and $2\tau2\mu$ channels \cite{Curtin:2013fra}, which require BR$(h\to a_1a_1)\lsim0.1$. Light singlet-like $a_1$ states with masses from a few GeV to $M_h/2$ remain viable after the constraints from LEP, the LHC Higgs data, the $h\to a_1a_1$ searches, radiative $\Upsilon$ decays and $B$ physics \cite{Domingo:2010am,Bomark:2014gya,Heng:2025gnmssm}, with $\xi\tan\beta$ at most of order unity for $M_a\lsim10$ GeV, in agreement with eq.~(\ref{eq:gabbNMSSM}). For $M_a\approx9$--11 GeV, the mixing with the $\eta_b$ states must also be taken into account \cite{Domingo:2011rn}. In the NMSSM, the light pseudoscalar is therefore an mALm in the Type II model with $\xi\ll1$, whose most direct probe is the Yukawa radiation process $Z\to b\bar ba_1,\tau^+\tau^-a_1$ at the Tera-$Z$.

\underline{Summary}.\\ 
The various realizations of the mALm and their status are summarized in Table~\ref{table:realizations}. The pure 2HDM, with $\xi=1$ and thus the largest couplings, survives only in narrow windows with $\tan\beta\approx1$--3 and $H,H^\pm$ states of a few hundred GeV. The extensions with a singlet pseudoscalar, the 2HD+a model and the 2HDM with a complex singlet, are viable in all four configurations with $\xi\approx0.5$--0.9, the $haa$ coupling being cancelled by the portal couplings. Finally, the NMSSM, where the light state is naturally a pseudo Nambu--Goldstone boson, provides a Type II mALm with $\xi\ll1$ and $\xi\tan\beta$ at most of order unity. In all cases, the branching ratios of the $a$ boson are those of the mALm, the production rates are obtained by the replacement $g_{aff}\to\xi\, g_{aff}$, and the Yukawa radiation process at the Tera-$Z$ run of the FCC-ee probes a large part of the parameter space.

\begin{table}[H]
\renewcommand{\arraystretch}{1.3}
\begin{center}
{\small
\begin{tabular}{|l|c|c|l|}
\hline
Model & Types & $\xi$ & Status \\ \hline
2HDM & II, Y & 1 & only $\tan\beta\approx1$, $M_{H^\pm}\approx580$--700 GeV \\
2HDM & I, X & 1 & window at $\tan\beta\approx1$--3; $H\to Za$ for $M_a\gsim30$ GeV \\
2HD+a & I, II, X, Y & $\approx0.5$--0.9 & viable; $g_{haa}=0$ through the portal couplings \\
2HDM+$S$ & I, II, X, Y & $\approx0.5$--0.9 & viable; small mixing of $h$ with the CP-even singlet \\
NMSSM & II & $\ll1$ & viable for $\xi\tan\beta\lsim1$ at low $M_a$ \\ \hline
\end{tabular}}
\vspace*{1mm}
\caption{Realizations of the mALm, with the allowed range of the mixing factor $\xi$ and their status.}
\label{table:realizations}
\end{center}
\vspace*{-8mm}
\end{table}

\bibliographystyle{unsrt_hep}
{\small
\let\oldthebibliography\thebibliography
\renewcommand{\thebibliography}[1]{\oldthebibliography{#1}\setlength{\itemsep}{0pt}\setlength{\parskip}{0pt}\renewcommand{\baselinestretch}{1.1}\normalsize }
\bibliography{biblio}
}

\end{document}